%% file: manuscript.tex
\pdfoutput=1
\PassOptionsToPackage{hyphens}{url}
\documentclass[letterpaper,twocolumn,10pt]{article}
\usepackage{usenix-2020-09}
\input{./sections/package.tex}

\usepackage[english]{babel}
\newcommand{\sys}{TileKV\xspace}
\newcommand{\vllm}{vLLM\xspace}

\newcommand{\sglang}{SGLang\xspace}
\newcommand{\slos}{SLOs-Serve\xspace}
\newcommand{\distserve}{DistServe\xspace}
\newcommand{\llamacpp}{llama.cpp\xspace}
\newcommand{\ovms}{OpenVINO\xspace}
\newcommand{\turbo}{TurboQuant\xspace}

\begin{document}
\title{\Large \bf Rearchitecting the KV Cache for On-CPU LLM Serving}
\date{}
\author{
{\rm Gyuyeong Kim and Soobin Cho}\\
Yonsei University
}
\maketitle

\begin{abstract}
\input{./sections/abstract.tex}
\end{abstract}

\input{./sections/introduction.tex}
\input{./sections/motivation.tex}
\input{./sections/design.tex}
\input{./sections/implementation.tex}
\input{./sections/evaluation.tex}
\FloatBarrier
\input{./sections/relatedwork.tex}
\input{./sections/conclusion.tex}
\label{lastpage1}
\input{./sections/ack.tex}

\bibliographystyle{plain}
\begingroup
\sloppy
\setlength{\emergencystretch}{3em}
\bibliography{./gykim,./tilekv}
\endgroup

\label{lastpage2}
\end{document}

%% file: sections/package.tex
\usepackage{tikz}
\usetikzlibrary{positioning,arrows.meta,calc,patterns,decorations.pathreplacing,fit,backgrounds,shadows}
\usepackage{xurl}
\hypersetup{breaklinks=true}
\usepackage{epsfig,graphicx,endnotes,subfig,multirow,amsmath,amssymb,algorithm,algpseudocode}
\usepackage{xcolor,xspace,booktabs}
\newcommand\StateX{\Statex\hspace{\algorithmicindent}}%
\usepackage{balance}
\usepackage{pifont}
\usepackage{colortbl}
\usepackage{enumitem}
\usepackage{flushend}
\usepackage[T1]{fontenc}
\usepackage{color,soul}
\usepackage{threeparttable}
\usepackage{placeins}
\newcommand{\figfontS}{\fontfamily{Crlt-LF}\fontsize{8}{9.2}\selectfont}

\definecolor{ykInk}{HTML}{1F2328}
\definecolor{ykNavy}{HTML}{123F7C}
\definecolor{ykBlue}{HTML}{3C6CB0}
\definecolor{ykBlueM}{HTML}{B4C7E7}
\definecolor{ykBlueL}{HTML}{DAE3F3}
\definecolor{ykGold}{HTML}{C9962B}
\definecolor{ykGoldM}{HTML}{FFE699}
\definecolor{ykGoldL}{HTML}{FFF2CC}
\definecolor{ykSilver}{HTML}{8C9298}
\definecolor{ykSilverM}{HTML}{DBDBDB}
\definecolor{ykSilverL}{HTML}{F2F2F2}
\definecolor{ykRed}{HTML}{C2473A}
\definecolor{ykRedL}{HTML}{F8CBAD}
\definecolor{ykGreen}{HTML}{3E8A63}
\definecolor{ykGreenL}{HTML}{C5E0B4}
\tikzset{
  yk/.style={font=\figfontS, text=ykInk},
  yklab/.style={font=\figfontS, text=ykInk, inner sep=0.8pt, align=center},
  ykregion/.style={draw=black, fill=ykBlueL, rounded corners=3pt, line width=0.5pt},
  ykgrayregion/.style={draw=black, fill=ykSilverL, rounded corners=3pt, line width=0.5pt},
  ykcomp/.style={draw=black, fill=white, rounded corners=3pt, line width=0.7pt, font=\figfontS,
                 text=ykInk, align=center, inner sep=2pt, minimum height=5mm,
                 drop shadow={shadow xshift=0.25mm, shadow yshift=-0.25mm, fill=black!18}},
  ykplain/.style={draw=black, fill=white, rounded corners=3pt, line width=0.5pt, font=\figfontS,
                  text=ykInk, align=center, inner sep=2pt, minimum height=5mm},
  ykdata/.style={draw=black, line width=0.45pt},
  ykkv/.style={draw=black, fill=ykGoldM, line width=0.45pt},
  ykkvnew/.style={draw=black, fill=ykBlueM, line width=0.45pt},
  ykw/.style={draw=black, fill=ykSilverM, line width=0.45pt},
  ykpill/.style={draw=black, fill=ykBlueL, rounded corners=4pt, font=\figfontS, inner sep=1.6pt},
  ykgo/.style={-{Latex[length=1.6mm,width=1.3mm]}, line width=0.75pt, draw=ykInk!80},
  ykdec/.style={-{Latex[length=1.6mm,width=1.3mm]}, line width=0.75pt, draw=ykNavy, dash pattern=on 2.2pt off 1.3pt},
  ykthin/.style={-{Latex[length=1.4mm,width=1.1mm]}, line width=0.55pt, draw=ykSilver!80!black},
  ykstep/.style={circle, fill=ykNavy, text=white, inner sep=0pt, minimum size=3.2mm,
                 font=\fontfamily{Crlt-LF}\fontsize{7}{7}\selectfont\bfseries},
  ykbrace/.style={decorate, decoration={brace, amplitude=1.1mm}, draw=ykInk!70, line width=0.5pt},
  ykgrid/.style={draw=ykSilver!70, line width=0.2pt},
}
\DeclareRobustCommand{\ykn}[1]{\tikz[baseline=(s.base)]\node[ykstep](s){#1};}

%% file: sections/abstract.tex
We present \sys, a new KV cache for prefix caching in LLM serving on CPUs with matrix engines.
Unlike existing KV caches for GPUs, \sys targets the time of reading cached KV, not only its size, because CPUs read cached KV at a far lower rate than GPUs.
On such CPUs, 1) a hit request is expensive because existing attention kernels read its cached prefix many times, and 2) a quantized KV format is not always faster because of type conversion at every read.
Specifically, \sys first ensures that the attention computations of a hit request share each read of its cached prefix, so that the request reads the prefix only a few times.
Second, to reduce the number of bytes to read, \sys stores cached KV as INT8, a type that the matrix engine can multiply directly without type conversion.
Lastly, \sys forms each step based on the predicted time of reading cached KV, to keep decode requests within their TPOT SLO.
We implement \sys in vLLM on CPUs with Intel AMX.
Experiments show that \sys improves goodput over vLLM by up to 48.3$\times$.

%% file: sections/introduction.tex
\section{Introduction \label{introduction}}
CPU servers are becoming a practical platform for serving large language models (LLMs).
Recent CPUs include \emph{matrix engines} (e.g., Intel AMX~\cite{intelamx}), which multiply small blocks of 8-bit integers (INT8) or 16-bit brain floats (BF16) held in two-dimensional registers, called \emph{tiles}, in a single instruction.
With these engines, a CPU server can serve models with a few billion parameters (e.g., 8B models), enough for chatbots~\cite{xeonchat} and many agentic tasks~\cite{slmagents,lenovoagent}.
CPU servers are a cheaper option for such models, as they can avoid the costs, power draw, and limited availability of GPU infrastructure~\cite{xeonchat,lenovoagent}.
As a result, LLM serving engines like vLLM~\cite{vllm} and SGLang~\cite{sglang} now support CPU-only serving for such models.

\begin{figure*}[t]
\centering
\includegraphics[trim=1pt 1pt 1pt 1pt,width=31736453sp,height=5350708sp]{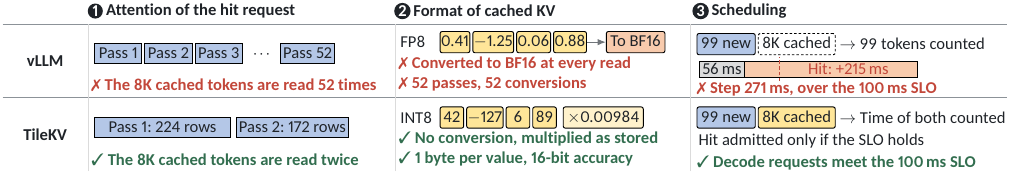}\space{}
\caption{Comparison to \vllm for a step with two decode requests and a hit request of 99 new tokens over 8K cached tokens. \ding{182} \vllm makes 52 passes over the prefix, and \sys two. \ding{183} \vllm converts FP8 KV at every read, and \sys multiplies 8-bit KV as stored. \ding{184} \sys counts the time of reading cached tokens, not only new tokens, to keep the TPOT SLO.}
\label{fig:compare}
\vspace{-3mm}
\end{figure*}
A key-value (KV) cache is essential for serving these models efficiently.
It stores the keys and values of past tokens so that the model can reuse them when generating the next token.
Prefix caching extends this reuse across requests that share a common prefix, allowing later requests to skip recomputing the keys and values for that prefix~\cite{cachedattention,mooncake,pensieve}.
Unfortunately, the existing serving engines still use their GPU KV cache design on CPUs.
This design focuses on fitting the KV cache in GPU memory or moving it there quickly from host memory~\cite{vllm,sglang,cachedattention,pensieve,mooncake}.
However, on CPUs, the time of reading cached KV is as important as its size.
This is because a decode step reads the cached context of its requests from memory, but the memory bandwidth of a CPU is limited.
For example, reading 80\,GB takes about 24\,ms on an H100 SXM GPU at its 3.35\,TB/s~\cite{h100}, but about 260\,ms on a CPU with eight channels of DDR5-4800 at 307\,GB/s, more than ten times longer.
Therefore, within a given time-per-output-token (TPOT) service-level objective (SLO), a CPU can read only a small fraction of its KV cache per decoding step.

Under this tight budget, two premises behind GPU KV caches fail on CPUs.
\begin{itemize}[noitemsep,leftmargin=*]
\item First, \emph{a hit request is cheap}.
A \emph{hit request} reuses the KV of a cached prefix and computes only its new tokens.
A GPU can read this prefix quickly, and GPU schedulers fill a step by counting only the new tokens~\cite{sarathi,slosserve}.
However, each new token still attends over the entire cached prefix, and on CPUs, existing attention kernels repeatedly read that prefix for every few new tokens.
Even with the L3 cache, every pass has to move it into a core again.
These repeated reads lengthen the step time and delay all decode requests.

\item Second, \emph{a smaller KV format is faster}.
A quantized format such as FP8 reduces the number of bytes read, improving read rates.
GPU kernels can hide the cost of converting quantized values to 16 bits behind memory reads~\cite{kvquant,qserve}.
However, CPU matrix engines cannot multiply FP8, and attention kernels convert it on the cores at every read of the cached KV.
For hit requests with many new tokens that read the prefix multiple times, the conversion can take longer than the memory savings from quantization.
\end{itemize}
In this context, we ask the following question: \emph{how can we build a KV cache that makes prefix reuse efficient on CPUs with matrix engines?}

To answer this question, we present \sys, a KV cache for LLM serving on CPUs with matrix engines.
Unlike GPU caches, \sys focuses on how long each step spends on cached KV, not only on how much cached KV fits in memory.
Specifically, \sys changes three factors in step time: how often a hit request reads each block of its prefix, how long each read takes, and how much cached KV each step reads, as illustrated in Figure~\ref{fig:compare}.
First, \emph{shared-read hit attention} stacks the new tokens and grouped query heads of a hit request into tile rows and shares each read of a prefix block among hundreds of these rows (\S\ref{sec:design-hit}).
Second, \emph{engine-native KV} stores cached KV as INT8 values with one scaling factor per token and head, applied outside the stored integers such that the matrix engine multiplies them directly. This allows decode and hit requests to use cached KV with few new tokens, without type conversion, while preserving the accuracy of 16-bit KV (\S\ref{sec:design-format}).
Third, \emph{context-aware step formation} admits hit requests and chunks of \emph{miss requests}, which have no cached prefix, to a step as long as decode requests can still meet their TPOT SLO (\S\ref{sec:design-sched}).

We implement a \sys prototype in vLLM on Intel Xeon CPUs with AMX.
On diverse workloads, \sys sustains up to 48.3$\times$ the goodput of vLLM while maintaining the accuracy of 16-bit KV.
In addition, \sys keeps its advantage across three models and multiple instances.

In summary, this work makes the following contributions:
\begin{itemize}[noitemsep,leftmargin=*]
\item We show that the KV caches of serving engines on CPUs keep the design of GPU caches, and that two premises of this design are invalid on CPUs with matrix engines.
\item We design \sys, whose shared-read hit attention and engine-native KV shorten the time each step spends on cached KV, and whose context-aware step formation keeps steps within the TPOT SLO when long miss requests compete with hit requests.
\item We implement \sys in vLLM and show that it can improve goodput over CPU serving systems with diverse workloads and models without losing accuracy.
\end{itemize}

%% file: sections/motivation.tex
\section{Background and Motivation \label{motivation}}
\vspace{-3mm}
\subsection{LLM Serving with KV Caches}

\noindent\textbf{LLM inference.}
An LLM is a stack of layers with trained weights.
Each layer contains \emph{linear layers} and \emph{attention}.
Linear layers multiply each token's vector by trained weight matrices to produce, among other outputs, a query, a key, and a value vector for that token.
Attention compares a token's query with the keys of all tokens up to and including that token, then sums their values using the resulting softmax weights.
In standard multi-head attention, several \emph{heads} run in parallel.
Each head has its own query, key, and value vectors, allowing different heads to attend to different tokens~\cite{transformer}.
This requires each head to read a separate set of keys and values for all tokens so far.
To reduce these reads, grouped-query attention (GQA)~\cite{gqa} divides query heads into groups and assigns one \emph{KV head} to each group.
For example, Llama-3.1-8B has 32 query heads and eight KV heads~\cite{llama31}.
The four query heads in each group use their own queries to attend over the same keys and values.

\noindent\textbf{Prefill and decode.}
An LLM processes a request in two phases.
The \emph{prefill} phase processes the prompt and produces the first output token.
The \emph{decode} phase then generates one output token per \emph{step}, one run of the model through all of its layers.
Each layer stores the keys and values (KV) of the tokens it has processed in a \emph{KV cache}~\cite{vllm}.
At each decode step, the model computes KV only for the most recently generated token and attends over both the new and cached KV.
Serving engines batch multiple decode requests into a single step~\cite{orca} and split long prefills into chunks that can share a step with decode requests~\cite{sarathi}.
A request meets its SLO if its time to first token (TTFT) and time per output token (TPOT) are within their respective limits.

\noindent\textbf{Prefix reuse.}
Prefix caching retains KV after a request finishes so that later requests can reuse it.
A \emph{hit} occurs when a later request's prompt begins with a cached prefix, and a \emph{miss} occurs otherwise.
During prefill, a \emph{hit request} reuses the KV of its cached prefix and computes KV only for its \emph{new tokens}, the prompt tokens after that prefix~\cite{vllm,sglang}.
A \emph{miss request} computes KV for its entire prompt.
Hits are common in real services. For example, Mooncake's conversation workload averages about 12K input tokens per request and has a prefix caching ratio of about 40\%~\cite{mooncake}.
SGLang reports cache hit rates of 52\% and 74\% for two models in Chatbot Arena~\cite{sglang}.

\subsection{A Case of LLM Serving on CPUs}

\noindent\textbf{Why serve LLMs on CPUs?}
Models of a few billion parameters are argued to be enough for many invocations of agentic systems~\cite{slmagents}.
For example, Intel~\cite{xeonchat} demonstrates a chatbot using Llama-3.1-8B with vLLM on CPU servers under a TPOT SLO of 100\,ms. Lenovo~\cite{lenovoagent} also builds a retrieval-augmented agent with the same model on Xeon 6 CPUs.
CPU servers are also a cost-effective option for such models~\cite{xeonchat,lenovoagent}.
In particular, a 7B-parameter model is 10 to 30 times cheaper to serve than one of 70B to 175B parameters~\cite{slmagents}.
A model of this size can leave a high-performance GPU like H100 underused with small batches~\cite{cllm}.

\noindent\textbf{CPU matrix engines.}
Recent server CPUs include a \emph{matrix engine}, such as Intel AMX~\cite{intelamx}, Arm SME~\cite{armsme}, and the Power10 MMA facility~\cite{power10mma}.
The x86 AI Compute Extensions~\cite{x86ace} specify such an engine for future Intel and AMD processors.
In AMX, each core has only eight two-dimensional registers, called \emph{tiles}, and a tile matrix multiply unit (TMUL)~\cite{sparamx,cpullm}.
A tile can hold 16 rows of 64 bytes, with 32 BF16 or 64 INT8 values per row~\cite{cpullm}.
One instruction multiplies two tiles and adds the product to a third.
As a result, a recent Xeon CPU reaches 40 TFLOPS, far more than its vector units (e.g., AVX-512) can provide~\cite{lia}.
Together, such models and matrix engines make a CPU server a practical and cost-effective platform for LLM serving.

\subsection{What Changes on a CPU \label{sec:motiv-premises}}
Serving engines such as vLLM~\cite{vllm} and SGLang~\cite{sglang} have attention kernels for CPUs, but their KV caches keep the design made for GPUs.
What changes most on a CPU is the \emph{read budget}, the amount of cached KV that one step can read within the TPOT SLO.
Table~\ref{tab:gpu-cpu} compares this budget with cache capacity for Qwen3-8B with 8-bit weights and activations on three processors: an H100 SXM GPU, a 28-core Xeon Gold 5512U, and a 16-core Xeon Silver 4514Y.
Within a TPOT SLO of 100\,ms, a GPU step has enough time to read its whole cache several times, but a CPU step can read only 7\% to 14\% of it.
Unlike the TTFT SLO, which allows for the time a processor needs to prefill a long prompt~\cite{splitwise}, the TPOT SLO stays the same on every CPU because users read at the same pace~\cite{etalon}.
Decode requests already spend part of this budget because each reads its whole cached context in every step.

\begin{table}[t]
\centering
\small
\setlength{\tabcolsep}{4pt}
\caption{GPU vs. CPUs for Qwen3-8B and a 100\,ms SLO.
}
\label{tab:gpu-cpu}
\begin{tabular}{lcc}
\toprule
 & Read per step & Share of an 80\,GB cache \\
\midrule
H100 SXM GPU & $\sim$300\,GB & $\sim$380\% \\
Xeon Gold 5512U & $\sim$11\,GB & $\sim$14\% \\
Xeon Silver 4514Y & $\sim$5.4\,GB & $\sim$7\% \\
\bottomrule
\end{tabular}
\end{table}

\noindent\textbf{Hit interference.}
A single hit request can dominate the time of a step, although it reads little from memory, because each of its new tokens attends over the entire cached prefix.
For decode requests, \vllm packs the four query heads in a group into the same \emph{pass}, one sweep of its kernel over the cached prefix, with room for only 8 tokens per pass (two 16-row tiles shared by four heads).
For a hit request, \vllm keeps the 8-token limit and processes one query head at a time, rereading the prefix on every pass.
For example, a hit request with 99 new tokens and an 8K-token cached prefix makes 52 passes over the prefix per group of four query heads, 13 passes of 8 tokens for each head (Figure~\ref{fig:compare}). The same 8K tokens are thus read 52 times to serve 99 new tokens.
The L3 cache holds the prefix between these passes, but they are costly even then, because the prefix does not fit in a core's L2 cache and the L3 cache is slow.
The cores can pull data from the L3 cache at no more than 613\,GB/s, less than a fifth of the memory bandwidth of an H100 GPU~\cite{h100}. At this rate, moving the prefix into their L2 caches for these passes takes half of the kernel's time.

\begin{figure}[t]
\centering
\subfloat[Hit interference]{\includegraphics[width=0.48\linewidth]{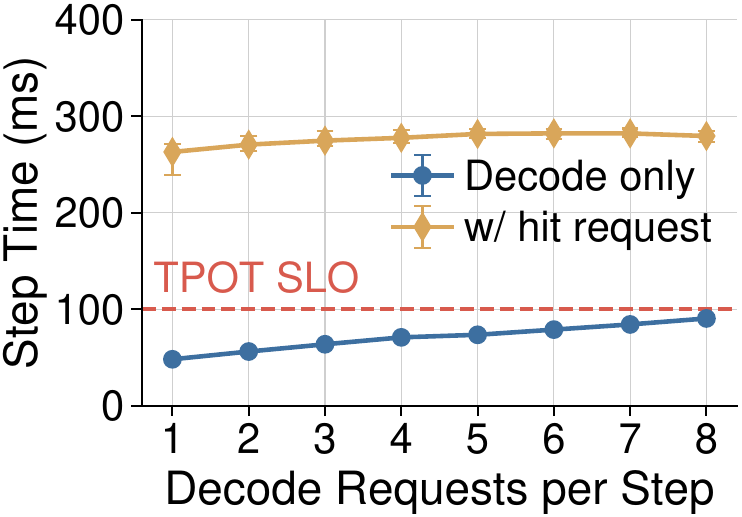}\label{fig:motiv-interf}}\hfill
\subfloat[FP8 KV on a CPU]{\includegraphics[width=0.48\linewidth]{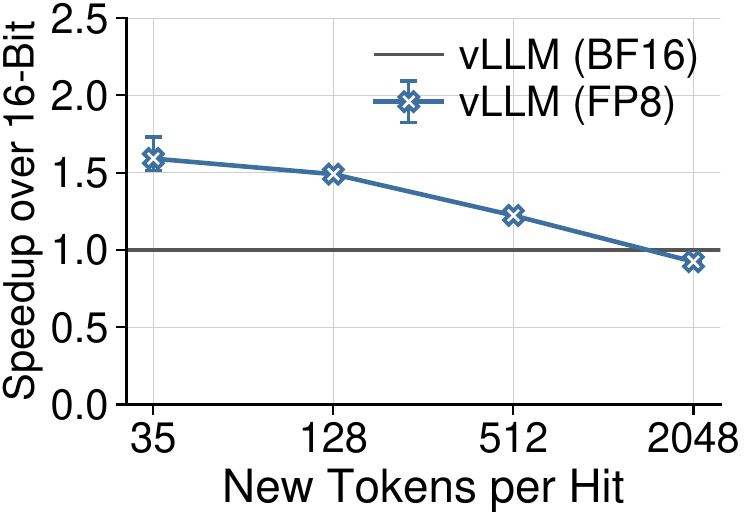}\label{fig:motiv-kvbytes}}
\caption{Limitations in \vllm on a CPU. (a) Even a single hit request can make a step violate the TPOT SLO; (b) The benefit of quantization shrinks rapidly.}
\label{fig:motiv-cpu}
\vspace{-3mm}
\end{figure}

Figure~\ref{fig:motiv-cpu}~(a) shows the effect on step time in the warm 8K workload, which consists of questions about 20 cached documents of about 8K tokens each.
A step with one hit request of about 100 new tokens takes over 260\,ms, 3.1$\times$ to 5.5$\times$ as long as a decode-only step with the same number of decode requests.
Every decode request in the step waits that long for its next token.
This \emph{hit interference} is more than twice the 100\,ms TPOT SLO.
These steps are few but take a large share of the time. At request rates of 0.32 to 1.3\,req/s, they make up only 7\% to 13\% of all steps but consume 22\% to 40\% of the busy time.
Most of the extra TPOT of decode requests that miss the SLO, 70\% to 74\%, comes from attention over the cached prefixes of these hit requests.

\noindent\textbf{Type conversion at every read.}
Quantizing cached KV reduces the number of bytes read, but it can slow down a hit request on a CPU.
For example, in the FP8 KV path of \vllm, the attention kernel converts cached FP8 values to BF16 before multiplication, because the matrix engine supports only INT8 and BF16.
GPU kernels for quantized KV also convert values before multiplying them, but they can hide the conversion behind memory reads~\cite{kvquant,qserve}.
On a CPU, the cores convert the values in every pass, and the passes read the prefix from the L3 cache, which leaves little memory time to hide the conversion behind.
A hit request with many new tokens reads its prefix many times, as described above, and the repeated conversions can take more time than the quantization saves on memory reads.

Figure~\ref{fig:motiv-cpu}~(b) shows this effect with the FP8 KV of \vllm.
FP8 KV is faster than 16-bit KV for hit requests with few new tokens, and its advantage shrinks as the number of new tokens grows.
When processing 2,048 new tokens, the FP8 path runs at 0.92$\times$ the speed of the 16-bit path, slower even though it reads half the KV bytes.

\noindent\textbf{Takeaways.}
On CPUs, a hit request is no longer cheap, and a smaller KV format is no longer faster.
A hit request skips the prefill of its cached prefix, but its new tokens still attend over that prefix. Because the serving engines read the prefix again for every few new tokens, a long prefix delays every decode request in the same step.
A quantized format reads fewer bytes, but every read pays a type conversion. With many new tokens, it can take more time than the smaller reads save.
Both costs add to the time of a step, whose read budget already runs out long before the cache fills.

%% file: sections/design.tex
\section{\sys Design \label{design}}

\subsection{Overview \label{sec:design-overview}}

\begin{figure}[t]
\centering
\includegraphics[trim=1pt 1pt 1pt 1pt,width=15509610sp,height=10311244sp]{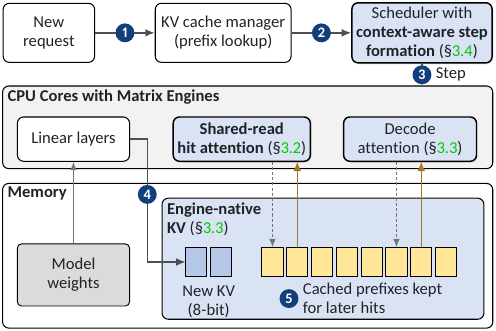}\space{}
\caption{\sys architecture. 
}
\label{fig:overview}
\vspace{-3mm}
\end{figure}

\sys is a KV cache that runs inside an LLM serving engine on a CPU with a matrix engine.
\sys maintains the cache manager and modifies the scheduler, attention kernel, and the bytes per cache block.
These three, in order, set the amount of cached KV read at each step, the frequency with which hit requests read each prefix block, and the time taken for each read.
Figure~\ref{fig:overview} follows one request through the engine.

\noindent\ykn{1}~\textbf{Prefix lookup.}
When the request arrives, the KV cache manager finds the longest cached prefix of its prompt, as in existing engines.
It keeps KV in fixed-size blocks and looks up the blocks of a new prompt by a hash of their tokens and of all tokens before them.
The request reuses these blocks and computes the rest of its prompt as new tokens.
Requests range from miss requests with no cached prefix to hit requests with nearly all of the prompt cached.

\noindent\ykn{2}~\textbf{Step formation.}
The scheduler decides which prompts join the decode requests in each step (\S\ref{sec:design-sched}).
It predicts the time of a step with a cost model, measured once for each CPU and model, that counts both the new tokens of each prompt and its reads of cached context.
It admits a prompt only while every decode request in the step can still meet its TPOT SLO, unless the prompt would otherwise miss its TTFT SLO.

\noindent\ykn{3}~\textbf{Attention in the step.}
In the step, the linear layers run on the matrix engine as usual.
Shared-read hit attention computes every request with more than one new token, including hit requests and chunks of miss requests (\S\ref{sec:design-hit}).
It also computes the decode requests in the same step.
In a decode-only step, decode attention computes the decode requests, and both kernels read the cached blocks as they are stored.

\noindent\ykn{4}~\textbf{Writing new KV.}
In each layer, before attention, the keys and values of the new tokens are written into cache blocks as engine-native KV, INT8 values with one scaling factor per token and head, applied outside the stored integers such that the matrix engine multiplies them directly (\S\ref{sec:design-format}).

\noindent\ykn{5}~\textbf{Keeping prefixes.}
After the request finishes, its blocks stay in the cache, and a later request with the same prefix becomes a hit request.
The KV cache manager evicts unused blocks in least-recently-used order, as in existing engines.

\subsection{Serving Hit Requests with Full Tiles \label{sec:design-hit}}

The main time cost of a hit request on a CPU is the attention of its new tokens over the whole cached prefix.
Each new token has one query vector per query head, and the matrix engine takes each query vector as one row of a 16-row tile.

The prefix of a hit request is small enough to stay in the L3 cache, but the L3 cache is still slow for this attention (\S\ref{sec:motiv-premises}).
Above all, current kernels move the prefix from the L3 cache into the cores many times, for two reasons.
First, a kernel covers at most 32 rows in a single pass over the cached prefix because the matrix engine has only eight tiles.
A kernel stores its query rows in two 16-row tiles and uses the other tiles for keys and results.
Therefore, a hit request with tens to hundreds of new tokens needs many passes, and each pass moves the prefix into a core again, because it does not fit in a core's L2 cache.
Second, current kernels compute such a request one query head at a time, as prefill kernels do (\S\ref{sec:motiv-premises}), and repeat these passes for each query head.
Within a GQA group, these passes read the same keys because its query heads share one KV head.

\noindent\textbf{Shared-read hit attention.}
To address this, \sys fills the tile rows with queries that read the same keys.
All new tokens for a hit request and all query heads of one GQA group share the same cached keys and values.
\sys stacks these queries into the same tiles, as GPU kernels pack the query heads of a group~\cite{flashinfer}.
It then moves each cached block into a core once for as many rows as fit in the L2 cache, up to 512 rather than 32.
The engine still multiplies 32 rows at a time, but each cached block serves all these rows.
Each read also converts its values once for all these rows.
Therefore, a quantized KV format requires only one conversion per read rather than one per pass.
A hit request benefits from both steps at once, because it has few rows and a long cached prefix.

\begin{figure}[t]
\centering
\includegraphics[trim=1pt 1pt 1pt 1pt,width=15698177sp,height=8224154sp]{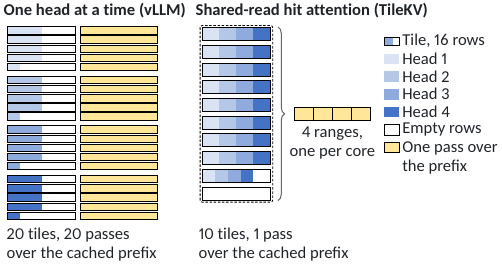}\space{}
\caption{Example of shared-read hit attention.
Each tile of \vllm makes its own pass over the cached prefix, and the ten tiles of \sys share one pass split across the cores.}
\label{fig:hit}
\end{figure}

\noindent\textbf{Splitting the prefix across cores.}
A hit request computes only its new tokens, which fill too few tile rows to keep all cores busy.
\sys uses its long cached prefix instead.
It splits the prefix into ranges and assigns pairs of a row block and a key range to the cores.
It chooses ranges based on their memory traffic and assigns several pairs per core.
These choices keep the load balanced when requests in a step differ in context length.
When a request needs more pairs to keep all cores busy, \sys also divides its rows into several row blocks, each of which reads the prefix once.
Among the splits that give every core several pairs, \sys picks the one with the least memory traffic. An extra row block reads the prefix once more, and an extra key range adds one partial result to merge.
For example, the 396 rows of the hit request in Figure~\ref{fig:compare} form two row blocks of 224 and 172 rows, and the request reads its prefix twice instead of 52 times.
Each core keeps the running maximum and sum of its softmax, and a final reduction merges the partial results of each row block, as GPU kernels do when they split a long sequence of keys~\cite{flashdecoding,flashinfer}.
Sharing reads costs padding and this reduction. The stacked rows of a request are padded to a multiple of 32 rows, and each row block needs one reduction over its ranges.

\noindent\textbf{Mixed steps.}
A step usually carries decode requests, hit requests, and chunks of miss requests together.
Shared-read hit attention serves every request with more than one new token, including chunks of miss requests.
One kernel call handles every request in this step, including decode requests.
The rows of each multi-token request are placed in their own tiles.
The call distributes the pairs of row blocks and key ranges for all these requests across the cores. Therefore, no core idles at the end of the step while another still reads a long prefix.
In a decode-only step, decode requests use the decode path of engine-native KV.
This path stacks the query heads of a group in the same way for a single new token (\S\ref{sec:design-format}).

\noindent\textbf{An example of shared-read hit attention.}
Figure~\ref{fig:hit} shows a hit request with 35 new tokens for a model with four query heads per KV head.
\vllm computes one head at a time in pieces of 8 new tokens.
Each head needs five tiles, and at least half of the 16 rows of every tile stay empty.
Every tile makes a pass of its own over the cached prefix (gold bars), 20 passes in all.
\sys stacks the 140 rows of the four heads into nine tiles and adds one tile of padding, because the kernel works in blocks of 32 rows. All ten tiles share one pass instead of 20. Each cached block moves into a core once and serves all ten tiles.
The cores split the pass into four ranges, and each core streams one range once.

\subsection{Storing KV for Direct Multiplication \label{sec:design-format}}

\begin{figure}[t]
\centering
\includegraphics[trim=1pt 1pt 1pt 1pt,width=15254913sp,height=6920242sp]{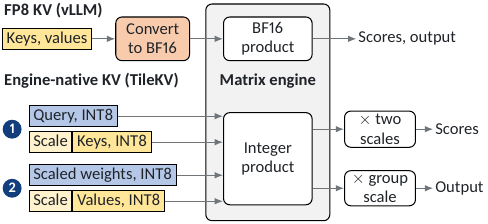}\space{}
\caption{Engine-native KV. FP8 KV is converted to BF16 before the matrix engine multiplies it. \sys stores INT8 values with one scale per token and KV head, which the matrix engine multiplies as stored.
}
\label{fig:format}
\vspace{-3mm}
\end{figure}

Every step reads the cached KV of all its decode requests, and every hit request reads its whole prefix.
Therefore, the KV format should take few bytes and avoid extra computation on each read.
A quantized KV format, such as FP8, is attractive since it uses half as many bytes as 16-bit KV. However, on a matrix engine, this format adds a type conversion to each read (\S\ref{sec:motiv-premises}), because the engine operates only on INT8 and BF16 values (Figure~\ref{fig:format}, top).
Shared reads reduce this to one conversion per read (\S\ref{sec:design-hit}), but a decode request still reads its whole cached context at every step and converts all of it each time.

\noindent\textbf{Engine-native KV.}
\sys stores KV as INT8 values, a type supported by the CPU matrix engine. Decode requests and hit requests with few new tokens then need no type conversion.
However, rounding a model value to an integer alone would lose most of its accuracy. For this reason, each token keeps one scaling factor (\emph{scale}) per KV head, the largest magnitude in that head divided by 127 (Figure~\ref{fig:format}).
A scale per token allows \sys to quantize a token alone when it is written, and a scale per head keeps one head's large values from reducing the precision of the other heads.
Each cached token takes about half the bytes of 16-bit KV (8.25 against 16 bits per value, counting one 32-bit scale for every 128 values).

\noindent\textbf{Multiplying without restoring the values.}
A kernel would normally first turn each integer back into its value by multiplying the integer by its scale.
However, restoring the original values at every read is a type conversion again, from INT8 to floating-point numbers.
\sys skips this step. The matrix engine multiplies the stored integers, and the scales are applied outside the engine (Figure~\ref{fig:format}).
\ykn{1} For the scores, the two scales factor out of the dot product. \sys quantizes the query to INT8 as well, and the engine computes the dot product of the integers.
\ykn{2} For the output, the scales do not factor out because the sum over tokens mixes values with different scales.
Unlike existing INT8 attention kernels~\cite{sageattention}, \sys multiplies each token's weight by the scale of its value before the sum and rounds the weights to INT8 with one scale per group of tokens.
A decode request uses the same two products, with its query heads stacked as in \S\ref{sec:design-hit}.

\noindent\textbf{Converting once when rows are many.}
Rounding the weights adds computation for every row of a request.
For a hit request with many new tokens, \sys instead converts each range of the prefix to BF16 once and uses that range for all rows of the request, which shared-read hit attention makes possible (\S\ref{sec:design-hit}).

\subsection{Context-Aware Step Formation \label{sec:design-sched}}

Shared-read hit attention and engine-native KV make each hit request faster, but a step can still take too long.
This happens when a step carries a hit request with a large cached prefix or a large chunk of a miss request, most often when the cache cannot hold all prefixes.
Every decode request in such a step waits until the step finishes before getting its next token.
Ideally, the scheduler should keep every step within its read budget (\S\ref{sec:motiv-premises}), that is, short enough for its decode requests to meet their TPOT SLO.
However, the schedulers of existing serving engines cannot bound the time of a step.
This is because they fill a step up to a fixed \emph{token budget}, the maximum number of new tokens in a step.
The budget counts a hit request's new tokens but not the amount of its cached context (\S\ref{sec:motiv-premises}).
This is hard to resolve by adjusting the budget because of the following trade-off.
Specifically, a large budget allows such steps to miss the TPOT SLO.
A small budget cuts miss requests into short chunks that leave part of the matrix engine unused.

\noindent\textbf{Context-aware step formation.}
Rather than counting tokens, \sys predicts the time of each candidate step, including its reads of cached context.
It admits prompts only while every decode request can still meet its TPOT SLO, unless a TTFT deadline would otherwise be missed.
Context-aware step formation has two parts as follows.
First, \emph{the cost model} predicts the time of a step.
Second, \emph{the algorithm} fills each step up to a limit that keeps every decode request on time.
Schedulers for GPUs also plan steps against SLOs with a performance model fitted to profiled runs, but their model counts only tokens~\cite{slosserve}.
The cost model of \sys adds a step's reads of cached context, which determine step time on a CPU (\S\ref{sec:motiv-premises}).

\noindent\textbf{Cost model.}
The cost model predicts the time of a step as the sum of three terms:
\[
\text{Step time} \;=\; \underbrace{a + b\,C}_{\text{Decode term}} \;+\; \underbrace{R(n)}_{\text{Row term}} \;+\; \underbrace{\textstyle\sum_{p} A(n_p)\,c_p}_{\text{Attention term}}
\]
The decode term is the time of a decode-only step.
This time grows with $C$, the total context length of the decode requests.
The row term is the extra time for the step's $n$ new tokens in the linear layers and in their attention over one another.
For each prompt $p$ in the step, the attention term adds the time for its $n_p$ new tokens to attend over the preceding $c_p$ tokens, a cached prefix or earlier chunks.
The decode term and the attention term are the time of the step's reads of cached KV. \sys enforces the read budget through this time rather than through bytes, because the same cached tokens take longer to read for a prompt with many new tokens than for a decode request.
\sys measures $a$, $b$, and the tables $R$ and $A$ once for each CPU and model, and it interpolates between the measured chunk sizes.

\begin{algorithm}[t]
\small
\caption{Context-aware step formation \label{alg:step}}
\begin{algorithmic}[1]
\StateX $-$ $\mathit{Dec}$: Decode requests
\StateX $-$ $\mathit{Prompts}$: Hit requests, miss requests, and chunks that wait
\State $s \gets$ smallest slack of $\mathit{Dec}$ \Comment{At most one future token}
\State Sort $\mathit{Prompts}$ by TTFT deadline, hopeless ones last
\State $t \gets$ predicted time of a step with a typical hit request
\State $\mathit{limit} \gets \max(\text{its TTFT SLO} - t,\ t)$
\State $\mathit{limit} \gets \min(\mathit{limit},\ \text{decode-only step time} + s)$ \Comment{With $\mathit{Dec}$ only}
\State $\mathit{Step} \gets$ \Call{Fill}{$\mathit{limit}$}
\If{the first prompt is late in steps of line 4 and not hopeless}
    \State $\mathit{Step} \gets$ \Call{Fill}{$\infty$} \Comment{Full token budget}
\ElsIf{$\mathit{Step}$ and $\mathit{Dec}$ are both empty}
    \State $\mathit{Step} \gets$ the first prompt, up to the minimum chunk
\EndIf
\State \Return $\mathit{Dec}$ and $\mathit{Step}$
\Statex
\Function{Fill}{$\mathit{limit}$}
    \For{each prompt $p$ in $\mathit{Prompts}$}
        \State $k \gets$ number of new tokens of $p$, within the token budget
        \If{the predicted time of the step with $k$ tokens of $p$ exceeds $\mathit{limit}$}
            \State $k \gets$ the largest chunk that fits
            \If{$k$ is below the minimum chunk}
                \State \textbf{break}
            \EndIf
        \EndIf
        \State Add $k$ tokens of $p$ to the step
        \If{$p$ is not complete}
            \State \textbf{break} \Comment{A chunk ends the step}
        \EndIf
    \EndFor
    \State \Return the step
\EndFunction
\end{algorithmic}
\end{algorithm}
\noindent\textbf{Bounding and filling a step.}
Every decode request has a \emph{slack}, the time by which it is ahead of its TPOT SLO, counted over at most one of its remaining output tokens.
A step may run longer than a decode-only step by at most the smallest slack, and it also leaves room for a hit request that arrives during the step to produce its first token in time (lines 1--5 of Algorithm~\ref{alg:step}).
Within this limit, the scheduler admits prompts in order of their TTFT deadlines (line 2). A prompt that does not fit in full gets the largest chunk that fits, but never less than a minimum chunk of 64 tokens, because shorter chunks leave the tiles of the matrix engine partly empty (lines 16--19).
When the first prompt would miss its TTFT deadline even after waiting for slack, the step takes the full token budget instead (lines 7--8).
A prompt that would be late even if it ran alone is \emph{hopeless} and goes last (line 2).
If no prompt fits, the step runs only the decode requests, or the first prompt up to the minimum chunk when no request is decoding (lines 9--10).
The token budget (2,048 tokens), the minimum chunk, and the typical hit request, the median of the last 256 hit requests, are not tuned per workload.

\begin{figure}[t]
\centering
\includegraphics[trim=1pt 1pt 1pt 1pt,width=15777886sp,height=7098687sp]{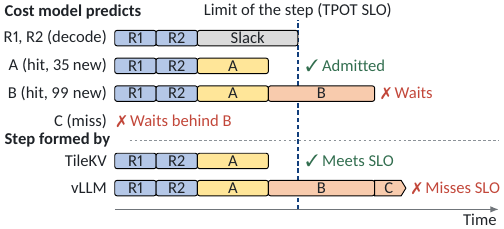}\space{}
\caption{Example of context-aware step formation. Unlike \vllm, \sys admits prompts while the predicted step time stays within the limit.
}
\label{fig:sched}
\end{figure}

\noindent\textbf{An example of step formation.}
In Figure~\ref{fig:sched}, two requests decode, and their smallest slack sets the limit of the step. Hit requests A and B share an 8K-token prefix. The cost model predicts a step within the limit with A (35 new tokens) and beyond it with B (99 new tokens). \sys admits A, B waits for more slack, and the miss request C waits behind it. \vllm instead counts only the 134 new tokens of A and B, admits both with a chunk of C, and misses the TPOT SLO.

\subsection{Discussion \label{sec:design-discussion}}

\noindent\textbf{Multi-instance deployment.}
\sys runs unchanged behind an existing cache-aware router, which sends each request to the instance that already caches its prefix~\cite{preble}.
GPU-based systems often add a KV cache store in host memory on every server~\cite{cachedattention,pensieve,mooncake,lmcache}. On a CPU server, such a store takes memory from the KV cache.
Therefore, \sys keeps one cache per instance and no separate store.
Deciding when to copy a popular prefix to another instance, as GPU systems do~\cite{mooncake,preble}, is left to future work.

\noindent\textbf{Other matrix engines.}
\sys depends on three properties of the engine. The engine computes INT8 products with 32-bit sums, uses tiles with many rows, and loads operands from memory in a fixed order~\cite{intelamx,cpullm}.
Arm SME~\cite{armsme,hellosme} and Power10's MMA facility~\cite{power10mma} also multiply INT8 values into 32-bit sums.
The x86 AI Compute Extensions~\cite{x86ace} define the same kind of engine for future x86 processors.
These engines differ in tile shape and operand order~\cite{hellosme,power10mma}.
Therefore, engine-native KV and shared-read hit attention need a different layout on each engine.
The cost model must still be measured per CPU.

\noindent\textbf{Larger and sparse models.}
Larger models take more time in the linear layers, and mixture-of-experts (MoE) models read only part of their weights per token~\cite{localmoe}.
Both change the decode term and the row term of the cost model, which \sys measures for each model.
Engine-native KV and shared-read hit attention operate on one KV head of one layer at a time. A model with more layers or KV heads only repeats these operations.
Neither technique needs a design change.
A group with more query heads fills more tile rows.

\noindent\textbf{Eviction.}
A waiting request holds no blocks. The KV cache manager looks up its prefix again whenever the scheduler considers it~\cite{vllmsched032}.
A hit request that waits then recomputes any part of its prefix evicted during the wait.
A policy that keeps blocks based on the cost of recomputing them~\cite{pensieve,marconi} is orthogonal to \sys and could be combined with it.

\noindent\textbf{Lower storage tiers.}
\sys keeps its cache in memory.
Some serving engines add a tier on SSDs below the cache and load evicted prefixes from that tier instead of recomputing them~\cite{cachedattention,mooncake,lmcache}.
Such a tier is orthogonal to \sys, and 8-bit KV also halves the bytes stored and loaded.
Our comparisons against 16-bit KV with a working set larger than the cache assume no such tier.

%% file: sections/implementation.tex
\section{Implementation \label{implementation}}

We implement \sys in vLLM 0.32~\cite{vllm} with its CPU backend, using AI coding agents. The implementation uses about 1.4K lines of C++ for the attention kernels and 0.8K lines of Python for the scheduler, cache integration, and calibration.

\noindent\textbf{Attention kernels.}
Shared-read hit attention and decode attention are C++ kernels that call the AMX tile instructions directly.
Both products of attention multiply INT8 values, with \texttt{TDPBSSD} for the scores and \texttt{TDPBUSD} for the output.
Each kernel quantizes a query vector to INT8 when it loads the vector.
For requests with many rows, such as chunks of miss requests, shared-read hit attention converts each range of cached values to BF16 once and multiplies with \texttt{TDPBF16PS}.
For groups of other than four query heads per KV head, shared-read hit attention also computes decode-only steps.

\noindent\textbf{Cache and scheduler.}
\sys adds engine-native KV to vLLM as a format of its KV cache. Therefore, prefix lookup, block allocation, and least-recently-used eviction remain those of vLLM, with blocks of 128 tokens.
When a new token is written, \sys quantizes its keys and values and stores the integers in the order in which the matrix engine loads its operands.
The scheduler is a subclass of the vLLM scheduler, and a calibration script measures its cost model once per CPU and model.
The script times hit requests with a BF16 variant of shared-read hit attention, whose time is within 13\% of that of the INT8 kernel.

%% file: sections/evaluation.tex
\section{Evaluation \label{evaluation}}

\subsection{Methodology \label{sec:eval-method}}

\noindent\textbf{Testbed.}
We run each experiment on a CloudLab c6620 node~\cite{cloudlab}. The server has one Intel Xeon Gold 5512U CPU~\cite{intel5512u} with 28 cores and AMX, and 128\,GB of DDR5-4800 memory in eight channels.
The server runs Ubuntu 24.04 with Linux 6.8, uses the performance governor, and has SMT disabled.
Every system runs the model on 26 cores, the front end on one core, and the load generator on the remaining core.
The multi-instance experiments use 5 c6620 nodes with 100GbE NICs. Four nodes each run one instance of the serving engine. The other runs the router and the load generator.

\noindent\textbf{Models.}
We use Qwen3-8B~\cite{qwen3} by default and Llama-3.1-8B-Instruct~\cite{llama31}, the model evaluated in a CPU serving guide~\cite{xeonchat}.
We also use Qwen3-30B-A3B~\cite{qwen3}, a MoE model with 3B of its 30B parameters active per token.
All models use INT8 weights and activations in their linear layers.
Four query heads share each KV head in the two 8B models, and eight do in Qwen3-30B-A3B. A token's BF16 KV takes 144\,KB in Qwen3-8B (a key and a value of 128 numbers for each of eight KV heads in 36 layers), 128\,KB in Llama-3.1-8B, and 96\,KB in Qwen3-30B-A3B.
Every system except P/D disaggregation uses the same 80\,GB for its KV cache, which leaves room in the 128\,GB of memory for the weights and the engine, or 70\,GB with Qwen3-30B-A3B, whose weights are larger.

\noindent\textbf{Compared systems.}
We compare \sys with five systems.
\begin{itemize}[noitemsep,leftmargin=*]
\item \vllm~\cite{vllm} 0.32 is the serving engine on which \sys builds. We run its CPU backend with prefix caching and chunked prefill at its default token budget of 2,048, with BF16 KV unless noted. We also evaluate its FP8 KV, the quantized format closest to engine-native KV, with the upstream fix for an underflow in its FP8 attention~\cite{vllmfp8fix}.
\item Sarathi-Serve~\cite{sarathi} is the representative chunked-prefill scheduler. We run it as the chunked prefill of \vllm with a token budget of 512. Budgets of 128, 256, and 1,024 tokens do not exceed the attainment of the default budget on LooGLE, the warm 16K workload, and chat.
\item \sglang~\cite{sglang} 0.5.23 is another serving engine that runs with its radix prefix cache and without torch.compile, with which its P50 TPOT exceeds 450\,ms in our setup.
\item \slos~\cite{slosserve} is a recent SLO-aware scheduler with a token-only cost model, the closest to context-aware step formation. We port it into \vllm.
\item P/D disaggregation in the style of \distserve~\cite{distserve} runs prefill and decode on separate cores. Its decode and prefill instances hold 44 and 12\,GB of KV cache and pass KV through a 12\,GB store in shared memory.
\end{itemize}

\begin{table}[t]
\centering
\caption{Workloads used in evaluation.
}
\label{tab:workloads}
\footnotesize
\setlength{\tabcolsep}{3pt}
\begin{tabular}{@{}p{0.27\linewidth}p{0.29\linewidth}rrr@{}}
\toprule
Workload & Prefix reuse & Prompt & Output & Cached \\
\midrule
LooGLE~\cite{loogle} & 105 documents & 8.0K & 12 & 99\% \\
Warm 4K/8K/16K & 20 documents & 4K--16K & 10 & 98--100\% \\
Chat (ShareGPT) & Earlier turns & 614 & 236 & 48\% \\
Agent~\cite{swebench} & Earlier calls & 14.5K & 46 & 97\% \\
Tool \& agent~\cite{mooncake} & Trace blocks & 6.6K & 24 & 67\% \\
Conversation~\cite{mooncake} & Trace blocks & 5.9K & 295 & 27\% \\
\bottomrule
\end{tabular}
\end{table}

\begin{figure*}[t]
\centering
\includegraphics[scale=0.375]{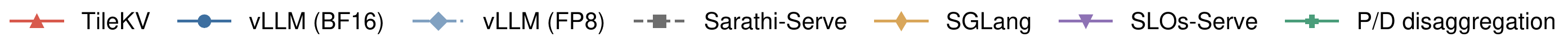}\\[-2pt]
\subfloat[LooGLE]{\includegraphics[width=0.24\linewidth]{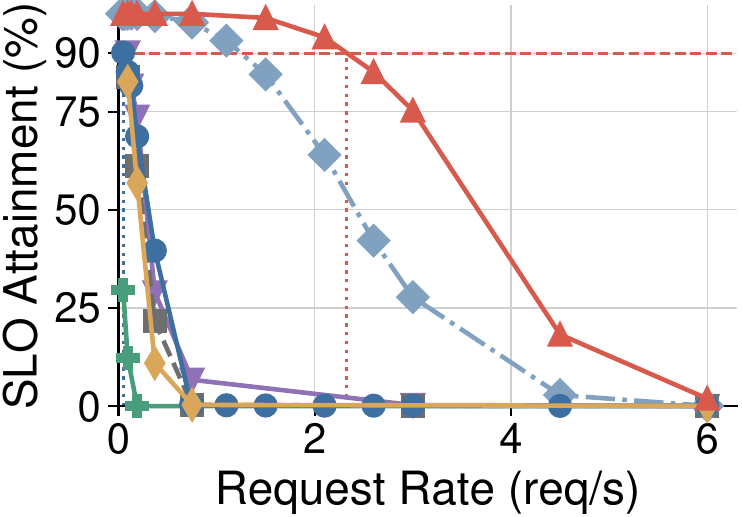}}\hfill
\subfloat[Warm 4K]{\includegraphics[width=0.24\linewidth]{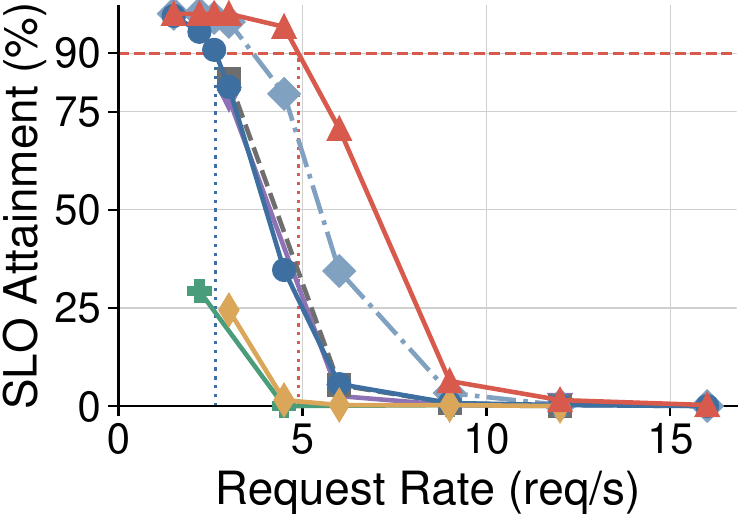}}\hfill
\subfloat[Warm 8K]{\includegraphics[width=0.24\linewidth]{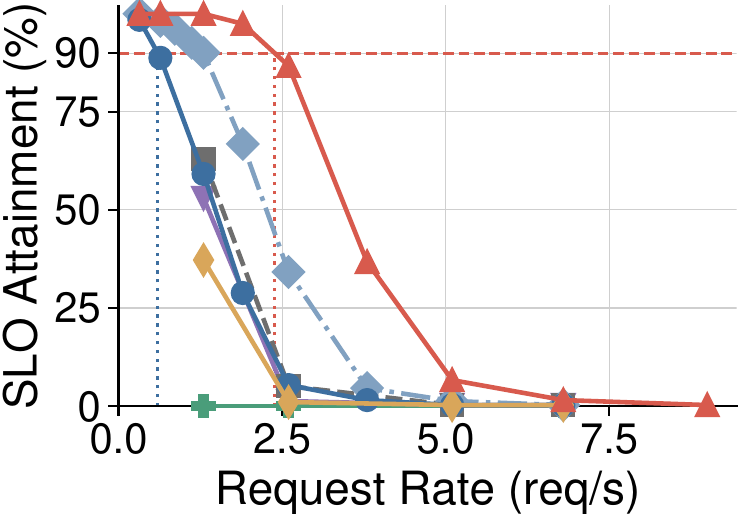}}\hfill
\subfloat[Warm 16K]{\includegraphics[width=0.24\linewidth]{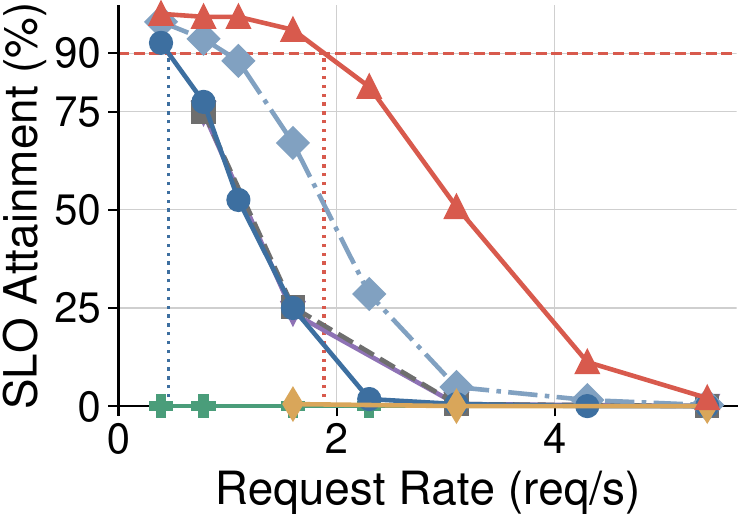}}\\[-4pt]
\subfloat[Chat]{\includegraphics[width=0.24\linewidth]{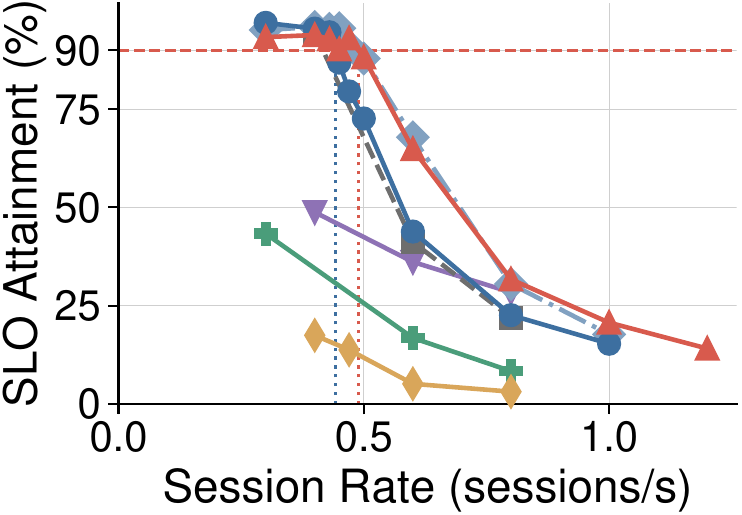}}\hfill
\subfloat[Agent]{\includegraphics[width=0.24\linewidth]{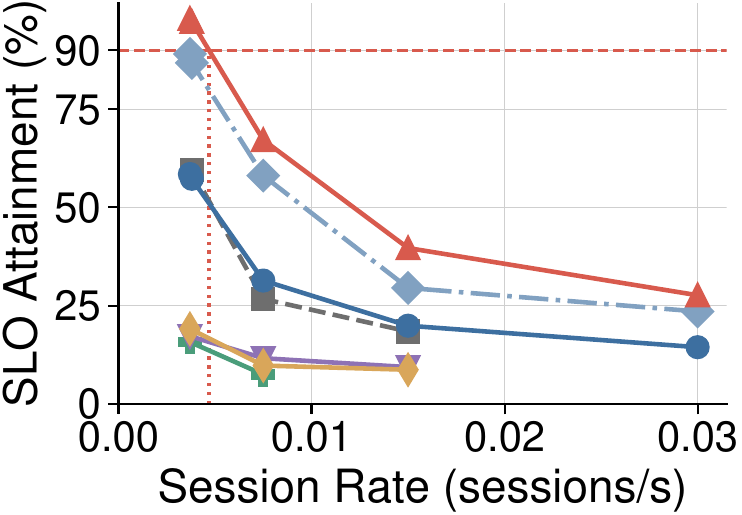}}\hfill
\subfloat[Tool \& agent]{\includegraphics[width=0.24\linewidth]{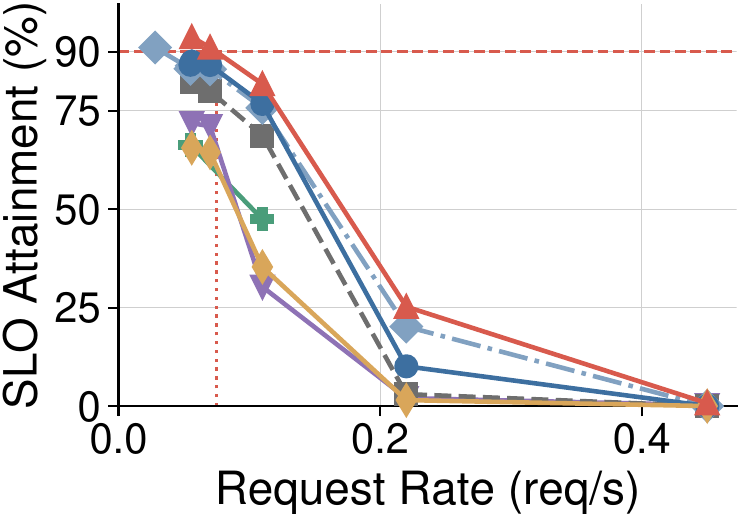}}\hfill
\subfloat[Conversation]{\includegraphics[width=0.24\linewidth]{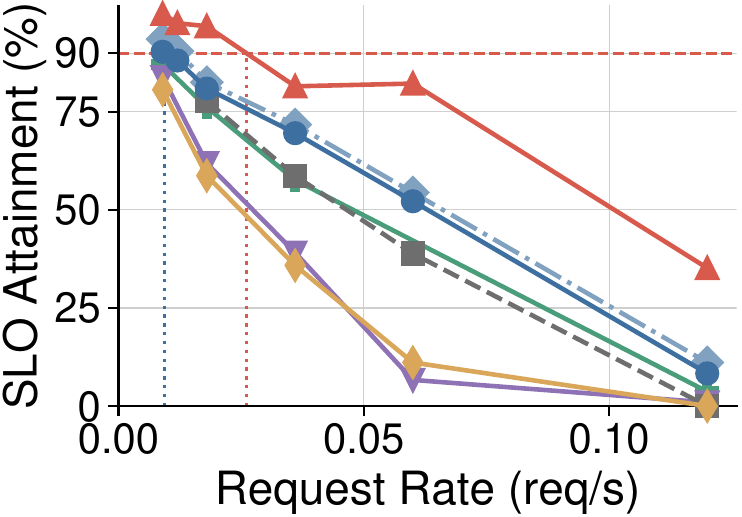}}
\caption{SLO attainment with different workloads. \sys sustains the highest load on every workload.}
\label{fig:eval-main}
\end{figure*}

\noindent\textbf{Workloads.}
Table~\ref{tab:workloads} lists the workloads of the main results. They cover document question answering, multi-turn chat, and agents.
LooGLE~\cite{loogle} has 1,951 questions about 105 long documents, which we cut at 8K tokens. The documents' 16-bit KV does not fit in the 80\,GB cache with either of the two 8B models.
The warm workloads use 392 questions about the first 20 documents, cut at 4K, 8K, or 16K tokens. Every request is a hit request.
Chat replays ShareGPT conversations with exponential think times averaging 60\,s~\cite{pensieve}. The agent workload replays coding-agent trajectories on SWE-bench~\cite{swebench} problems with the recorded gaps between tool calls.
The two Mooncake traces~\cite{mooncake} keep the prefix structure and timestamps of a production chat service. In the other workloads, requests or sessions arrive according to the same Poisson process for every system.
We send each document once before a run and fix every output to its length in the workload.
Each point is one run with one arrival seed.

\noindent\textbf{Metrics.}
We report SLO attainment, the share of requests that meet both their TTFT and TPOT SLOs, against the load. The load is the request rate (req/s). On chat and the agent workload, a session is one conversation or one trajectory, and the load is the session rate (sessions/s). We also report goodput, the load at which attainment falls to 90\%, the attainment goal of prior work~\cite{distserve}.
TPOT is the mean time between a request's output tokens. The TPOT SLO is 100\,ms, following a CPU serving guide~\cite{xeonchat}.
The TTFT SLO of a request is three times its unloaded prefill time, with a minimum of 0.5\,s. As in prior work~\cite{splitwise}, the TTFT SLO scales with unloaded latency.
A cached prefix shortens prefill, and the compared systems have different caches. To hold every system to the same limit, the unloaded prefill time counts only the tokens that are not cached in \vllm when the request arrives, or in the system itself at loads where \vllm has no run.
On LooGLE, the warm workloads, and the Mooncake traces, we count requests still open 30\,min after the last arrival as violations.

\subsection{Main Results}

\noindent\textbf{SLO attainment with different workloads.}
We measure SLO attainment on the eight workloads by varying the load and plot the results in Figure~\ref{fig:eval-main}.
We can see that \sys achieves the highest goodput on every workload.
The gain over \vllm is largest on LooGLE (48.3$\times$). This is mostly because engine-native KV holds twice as many tokens in the same cache, while \vllm repeatedly recomputes evicted documents.
On the warm workloads, both systems hold every document, and the gain grows with the length of hit prefixes, from 1.85$\times$ with 4K-token documents to 4.12$\times$ with 16K-token documents. This is because \vllm reads a longer prefix again for every few new tokens (\S\ref{sec:motiv-premises}), while \sys reads it only a few times and with half the bytes.
FP8 KV also halves the bytes per token and helps \vllm most on LooGLE, where more documents fit in its cache. Still, \sys outperforms \vllm (FP8) by 1.34$\times$ to 2.23$\times$ on the document and trace workloads, because \vllm (FP8) makes the same repeated passes over a prefix and converts it to BF16 in each pass.
The gain is smallest on chat (1.11$\times$ over \vllm and 1.02$\times$ over \vllm (FP8)), because chat prompts are short and only 48\% of their tokens come from the cache.
The gains hold with two more arrival seeds (25.6$\times$ and 38.3$\times$ on LooGLE) and with TTFT limits that count every prompt token regardless of any cache (17.2$\times$ on LooGLE).
\sglang and P/D disaggregation stay below 90\% attainment at every load.

\begin{figure}[t]
\centering
\includegraphics[scale=0.375]{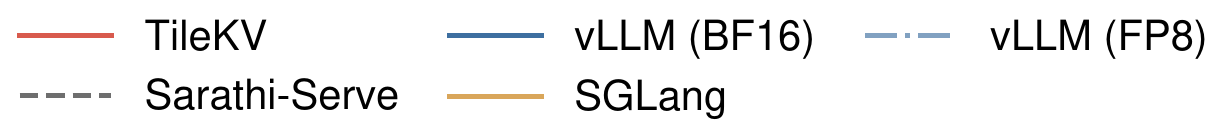}\\[-2pt]
\subfloat[TTFT]{\includegraphics[width=0.48\linewidth]{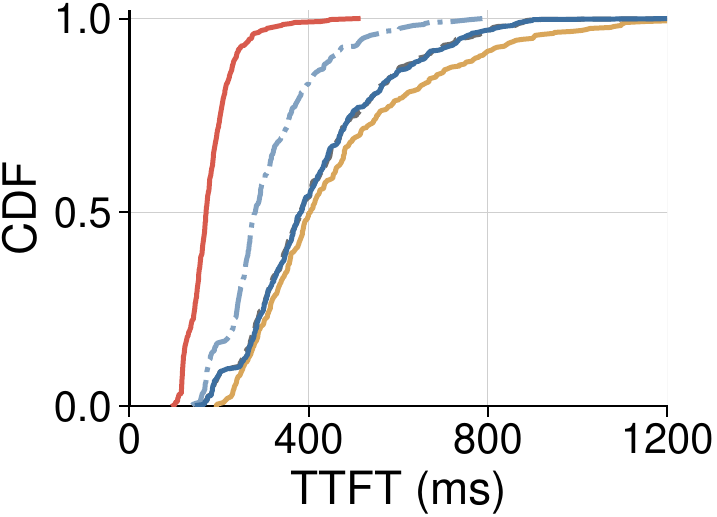}\label{fig:eval-ttft}}\hfill
\subfloat[TPOT]{\includegraphics[width=0.48\linewidth]{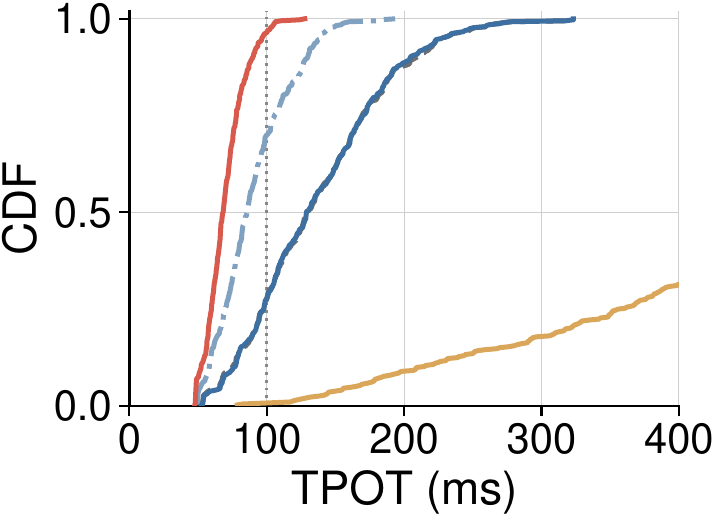}\label{fig:eval-tpot}}
\caption{Latency distributions in the warm 16K workload. Only \sys keeps nearly every request within the TPOT SLO.}
\label{fig:eval-latency}
\end{figure}

\noindent\textbf{Latency distributions.}
To see which SLO each system misses, we plot the distributions of TTFT and TPOT on the warm 16K workload in Figure~\ref{fig:eval-latency}. The load is 1.6\,req/s, the highest measured load at which \sys stays above 90\% attainment.
\sys keeps TPOT within the 100\,ms SLO for 96.2\% of requests. \vllm (FP8) does so for 69.9\%, and the three baselines with 16-bit KV for at most 28\%.
Thanks to shared-read hit attention and engine-native KV, a step that carries hit requests stays short in \sys, and its decode requests still meet the TPOT SLO. In the baselines, such a step delays every decode request in it, which is the hit interference of \S\ref{sec:motiv-premises}.

\begin{figure}[t]
\centering
\includegraphics[scale=0.375]{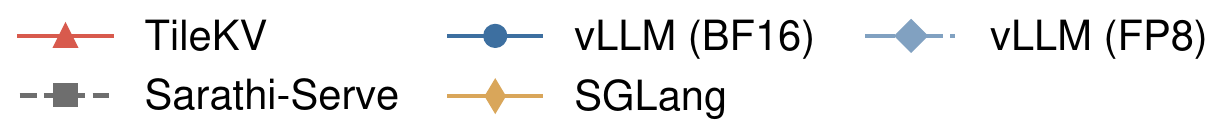}\\[-2pt]
\subfloat[Llama-3.1-8B]{\includegraphics[width=0.48\linewidth]{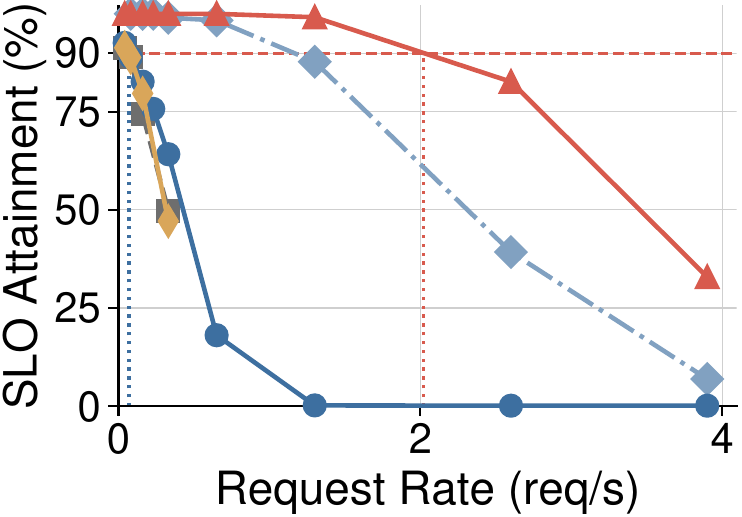}\label{fig:eval-llama-lg}}\hfill
\subfloat[Qwen3-30B-A3B]{\includegraphics[width=0.48\linewidth]{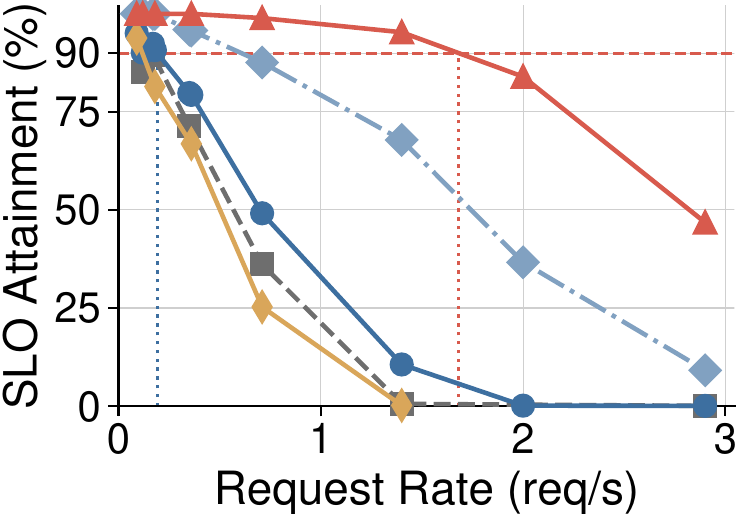}\label{fig:eval-moe-lg}}
\caption{Impact of models on LooGLE. \sys keeps the highest goodput with another dense model and with a MoE model.}
\label{fig:eval-models}
\end{figure}

\noindent\textbf{Impact of models.}
We repeat the LooGLE comparison with another dense model, Llama-3.1-8B, and with a MoE model, Qwen3-30B-A3B, to see whether the gain holds with other models.
Figure~\ref{fig:eval-models} shows that \sys keeps the highest goodput with both models.
With Llama, \sys outperforms \vllm by 29.3$\times$.
We suspect that the LooGLE gain is smaller than with Qwen3-8B because Llama needs less KV per token.
With Qwen3-30B-A3B, \sys sustains 1.68\,req/s, which is 8.8$\times$ the goodput of \vllm, while \sglang sustains 0.12\,req/s.
This gain is also smaller than with Qwen3-8B. This is because the MoE model needs 96\,KB of KV per token. As a result, the 70\,GB cache of \vllm holds 91\% of the documents' tokens, against 69\% with Qwen3-8B.
Thus, we can say that the benefit of \sys is not specific to one model.

\begin{figure}[t]
\centering
\includegraphics[width=\linewidth]{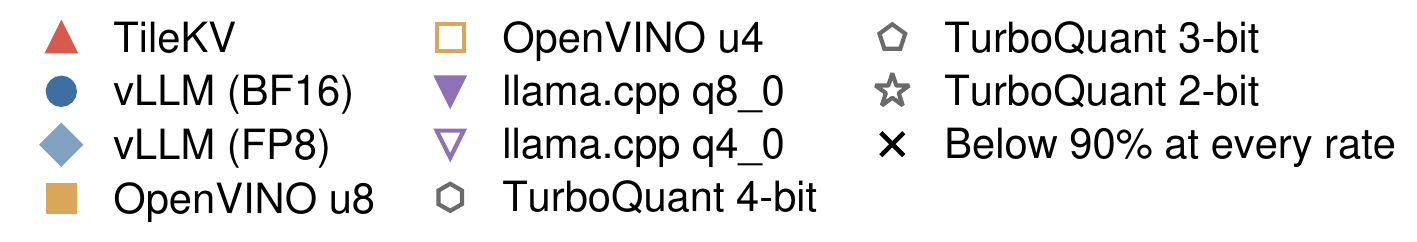}\\[-2pt]
\subfloat[LooGLE]{\includegraphics[width=0.48\linewidth]{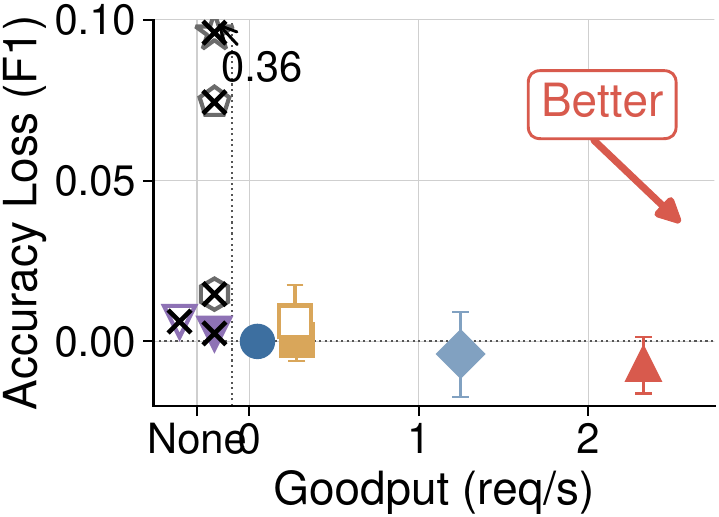}\label{fig:eval-tradeoff-lg}}\hfill
\subfloat[Warm 16K]{\includegraphics[width=0.48\linewidth]{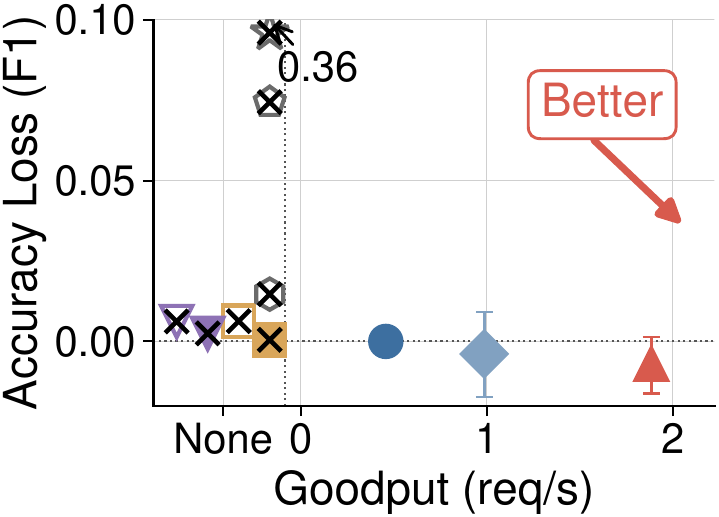}\label{fig:eval-tradeoff-w16}}
\caption{Comparison to quantized KV formats. \sys combines the highest goodput with the accuracy of 16-bit KV.}
\label{fig:eval-tradeoff}
\end{figure}

\noindent\textbf{Comparison to quantized KV formats.}
In this experiment, we compare \sys in accuracy and goodput with the FP8 KV of \vllm and with the 8-bit to 2-bit KV caches of \ovms Model Server, \llamacpp, and a community \turbo~\cite{turboquant}.
We report accuracy loss as the drop in F1 score on 150 LooGLE questions relative to 16-bit KV in the same serving engine.
Figure~\ref{fig:eval-tradeoff} shows that only \sys combines the accuracy of 16-bit KV with the highest goodput.
\sys changes the F1 score by only $+0.007$ (95\% confidence interval from $-0.001$ to $+0.016$), because each token keeps its own scale per KV head (\S\ref{sec:design-format}).
The change stays negligible with 394 questions, $-0.001$ (from $-0.007$ to $+0.006$), and rounding the attention weights alone accounts for $+0.002$ (from $-0.005$ to $+0.009$).
The closest format, the FP8 KV of \vllm, also maintains accuracy but sustains lower load, as in the main results.
The other formats either reduce the F1 score, by 0.074 to 0.361, or sustain much lower load.

\begin{figure}[t]
\begin{minipage}[t]{0.48\linewidth}
\vspace{0pt}%
\centering
\includegraphics[width=\linewidth]{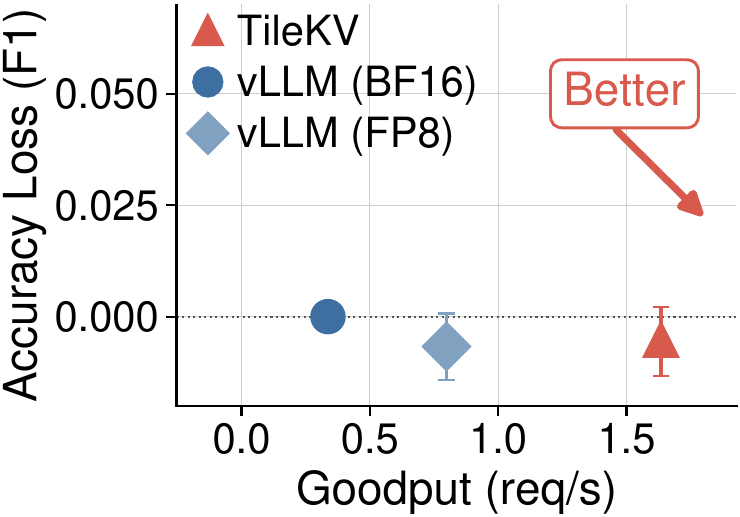}
\caption{Comparison on long-dependency questions.
}
\label{fig:eval-longdep}
\end{minipage}\hfill
\begin{minipage}[t]{0.48\linewidth}
\vspace{0pt}%
\centering
\includegraphics[width=\linewidth]{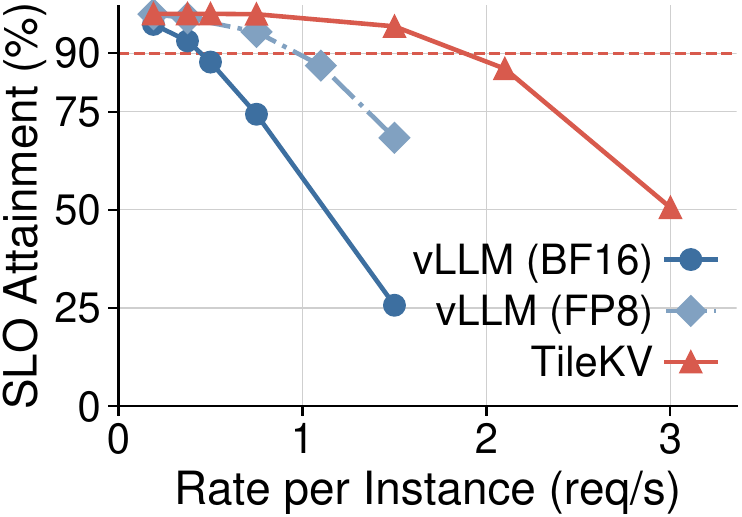}
\caption{Multi-instance deployment with four instances behind a cache-aware router. %
}
\label{fig:eval-cluster}
\end{minipage}
\end{figure}

\begin{figure}[t]
\centering
\subfloat[TPOT]{\includegraphics[width=0.48\linewidth]{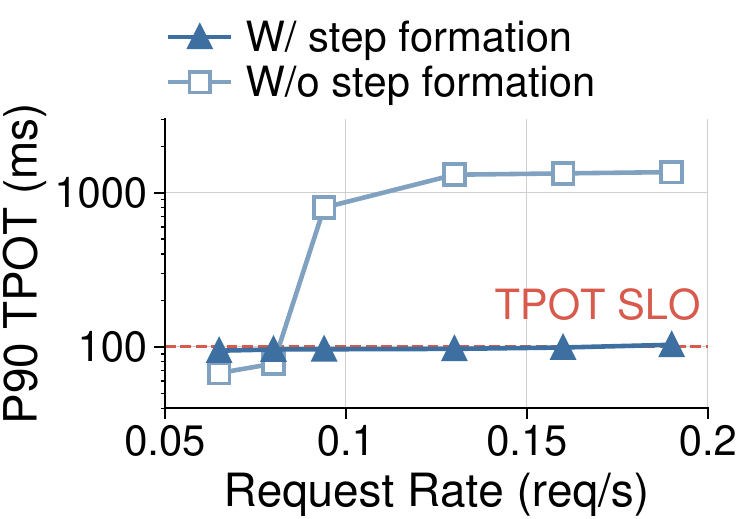}\label{fig:eval-stepform-tpot}}\hfill
\subfloat[TTFT]{\includegraphics[width=0.48\linewidth]{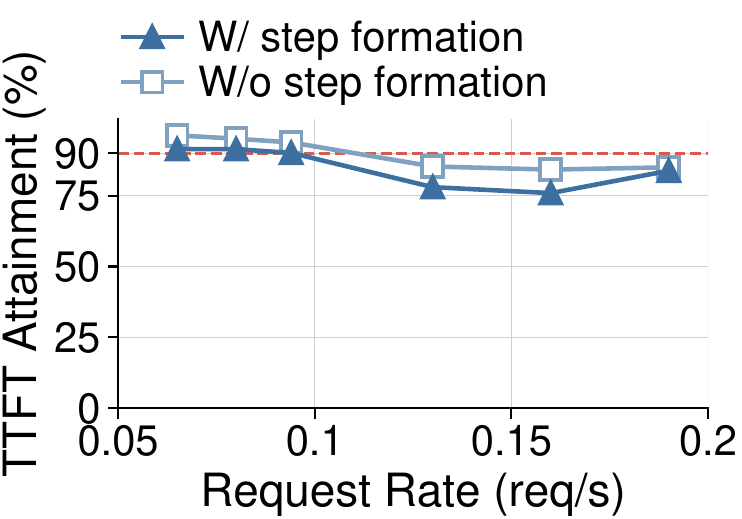}\label{fig:eval-stepform-ttft}}
\caption{Impact of context-aware step formation on LooGLE with 16K-token documents. It keeps the TPOT of decode requests at the SLO at a small cost in TTFT attainment.}
\label{fig:eval-stepform}
\end{figure}

\noindent\textbf{Comparison on long-dependency questions.}
Figure~\ref{fig:eval-longdep} repeats the comparison on the long-dependency questions of LooGLE, whose documents have about 16K tokens.
\sys again keeps the accuracy of 16-bit KV with the highest goodput.
\sys and the FP8 KV of \vllm stay within the confidence interval of 16-bit KV.
With documents of about 27K tokens, \sys stays within it as well ($-0.002$, from $-0.009$ to $+0.005$).
To measure goodput, we store 20 of the long-dependency documents and then send their 149 questions, as in the warm 16K workload.
On this workload, \sys sustains 1.63\,req/s, against 0.80\,req/s for \vllm with FP8 KV and 0.34\,req/s with 16-bit KV.

\noindent\textbf{Multi-instance deployment.}
We now show that \sys keeps its advantage when several instances serve requests behind a router.
We run four instances behind a router with the cache-aware policy ported from SGLang~\cite{sglang}, which sends each request to the instance that caches most of its prefix.
We send LooGLE questions about the same 105 documents, cut at 16K tokens to load four instances.
Figure~\ref{fig:eval-cluster} shows that \sys instances keep attainment above 95\% up to 1.5 req/s per instance, while \vllm instances fall to 74.4\% at 0.75 and \vllm (FP8) instances to 86.8\% at 1.1.
This is because the router only chooses the instance that caches a document, and a request still attends over its 16K-token prefix there, as on the warm 16K workload.
This means that \sys can run behind an existing cache-aware router without change (\S\ref{sec:design-discussion}).

\subsection{Ablation Study}

\begin{figure}[t]
\centering
\includegraphics[width=\linewidth]{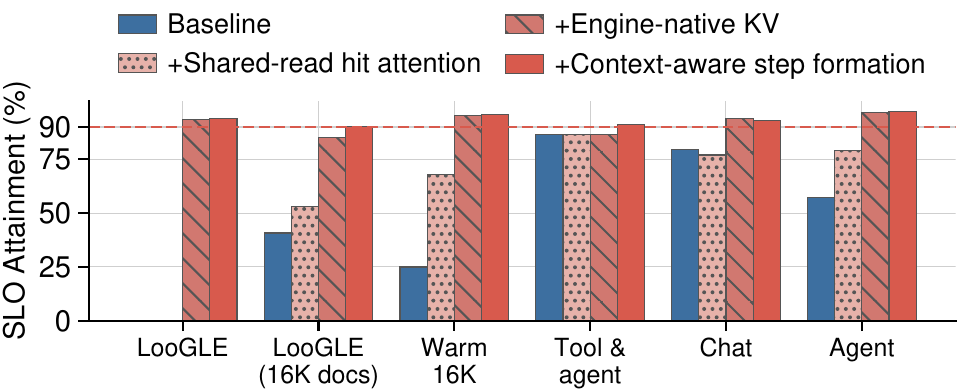}
\caption{Impact of each technique. Each one raises attainment where the cost it targets dominates.}
\label{fig:eval-ablation}
\end{figure}

\noindent\textbf{Impact of each technique.}
Figure~\ref{fig:eval-ablation} shows the effect of adding the techniques of \sys to the baseline, \vllm, one at a time. Each workload runs at the highest measured load at which \sys meets the SLOs for 90\% of requests.
We can see that the baseline stays below 90\% on every workload and that a different technique closes the gap on each.
Shared-read hit attention contributes most where hit requests dominate, from 25.0\% to 67.9\% on the warm 16K workload.
Engine-native KV contributes most on LooGLE (0.1\% to 93.3\%) and on chat (77.0\% to 94.0\%), because it raises cache capacity and halves the bytes read by each decode request. With engine-native KV, an 80\,GB cache holds 1.94$\times$ as many tokens (8.25 against 16 bits per value), and decoding is 1.37$\times$ faster per cached token.
Context-aware step formation adds the last points where long miss requests would delay decode requests, from 85.2\% to 90.1\% on LooGLE with 16K-token documents and from 86.7\% to 91.1\% on the tool-and-agent trace.
On its own, on \vllm, it raises attainment on LooGLE with 16K-token documents from 40.7\% to 54.3\%.
On chat, the other two techniques lower attainment slightly, by 2.5 and 1.0 points.

\noindent\textbf{Impact of context-aware step formation.}
Figure~\ref{fig:eval-ablation} counts both SLOs together, which hides what step formation protects. Here, we run \sys with and without it (the last two bars of the figure) on LooGLE with 16K-token documents and report the two SLOs separately.
Figure~\ref{fig:eval-stepform}~(a) shows that without step formation, the P90 TPOT jumps from 78\,ms to 800\,ms at 0.094\,req/s and reaches 1.36\,s at 0.19\,req/s. This is because a chunk of a long miss request takes far longer than 100\,ms and delays every decode request in its step (\S\ref{sec:design-sched}).
With step formation, the P90 TPOT stays between 94 and 103\,ms at every load, and at least 88.8\% of requests meet the TPOT SLO, against 48.8\% without it at 0.19\,req/s.
Figure~\ref{fig:eval-stepform}~(b) shows the cost. Long miss requests wait for steps with enough room, and TTFT attainment falls by up to 8.3 points.

\begin{figure}[t]
\centering
\subfloat[Speedup by new tokens per hit]{\includegraphics[width=0.48\linewidth]{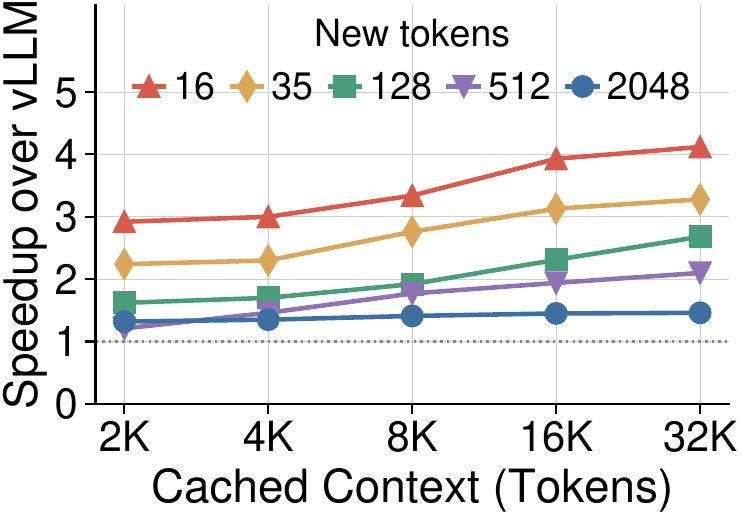}\label{fig:eval-kernel}}\hfill
\subfloat[Reads of the prefix per call]{\includegraphics[width=0.48\linewidth]{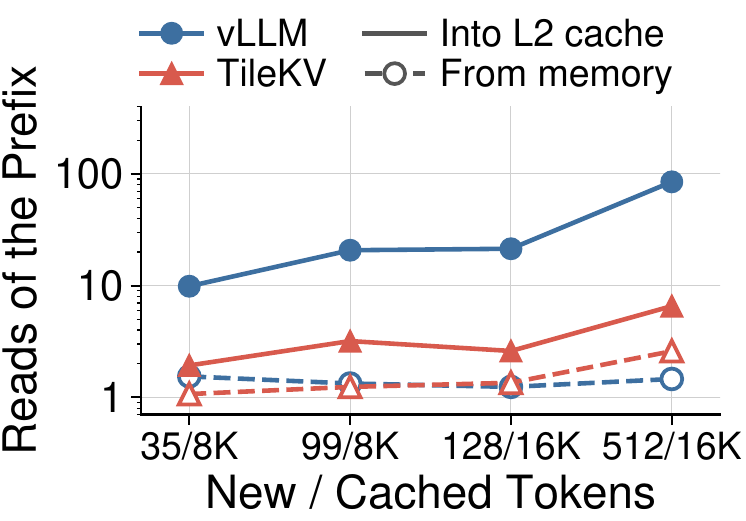}\label{fig:eval-reads}}
\caption{Impact of shared-read hit attention over 16-bit KV. It speeds up short queries over long prefixes the most. It brings the prefix into the cores' L2 caches far fewer times, while both kernels read it from memory about once.}
\label{fig:eval-attn}
\end{figure}

\noindent\textbf{Impact of shared-read hit attention.}
To isolate the effect of shared reads, we measure the per-layer time of shared-read hit attention and of the AMX attention kernel of \vllm, both over 16-bit KV.
Figure~\ref{fig:eval-attn}~(a) shows that shared-read hit attention is 1.46$\times$ to 4.12$\times$ faster for 16 to 512 new tokens over 4K to 32K cached tokens, and that the gain is largest for short queries over long prefixes, as in a hit request.
The gain is smallest for chunks of 2,048 tokens (1.35$\times$ to 1.46$\times$). This is because their tiles are already full and their time goes to computation rather than to reads.
Figure~\ref{fig:eval-attn}~(b) clarifies the reason with hardware counters. For 99 new tokens over 8K cached tokens, the kernel of \vllm brings the prefix into the cores' L2 caches 20.8 times and shared-read hit attention 3.2 times, while both read it from memory fewer than 1.4 times.
This means that the L3 cache serves the repeated passes of \vllm, and shared reads remove traffic between the L3 cache and the cores, not reads from memory.
A load-only loop fills the L2 caches at 613\,GB/s from the L3 cache and reads memory at 247\,GB/s. The kernel of \vllm fills them at 224 to 357\,GB/s, more than a third of what the L3 cache delivers, and shared-read hit attention at only 54 to 120\,GB/s.

\begin{figure}[t]
\centering
\includegraphics[width=\linewidth]{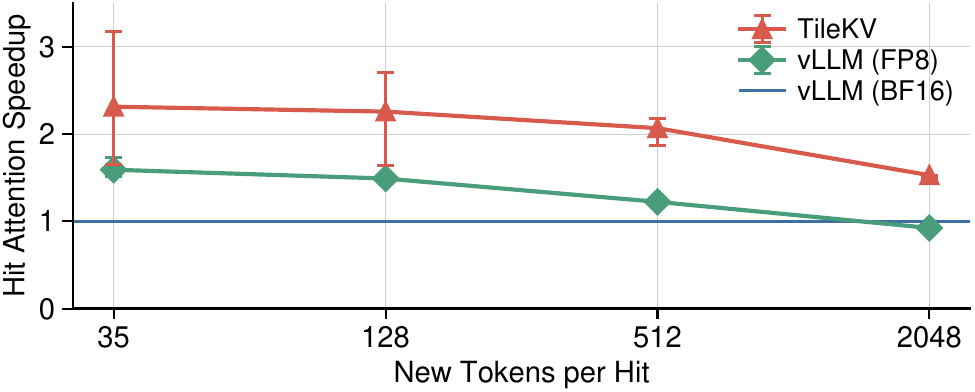}
\caption{Impact of KV formats on hit attention. Hit attention of \sys over engine-native KV and of \vllm over FP8 KV against that of \vllm over 16-bit KV, at 16K cached tokens (bars: 8K to 32K). \sys makes every hit request faster.}
\label{fig:eval-fmt}
\end{figure}

\noindent\textbf{Impact of KV formats on hit attention.}
We investigate how the KV format changes the time of a hit request. To do so, we time hit attention per layer with engine-native KV, with the FP8 KV of \vllm, and with its 16-bit KV.
Figure~\ref{fig:eval-fmt} shows that \sys over engine-native KV is 1.49$\times$ to 3.17$\times$ faster than \vllm for every hit request.
\sys is also faster than the FP8 path of \vllm, except for 35 new tokens over 8K cached tokens, where the two are about equal (1.65$\times$ and 1.73$\times$). We suspect that the padding and the reduction of shared reads (\S\ref{sec:design-hit}) weigh most in this case, which has the fewest rows and the shortest prefix.
The gain of the FP8 path shrinks with more new tokens and disappears at 2,048. This is because it converts the values at every read (\S\ref{sec:motiv-premises}), and the number of reads grows with the number of new tokens.
Shared-read hit attention also keeps its advantage for 1, 2, 4, and 8 query heads per KV head (1.4$\times$ to 2.6$\times$ over \vllm).

\subsection{Deep Analysis}

\begin{figure}[t]
\centering
\includegraphics[width=\linewidth]{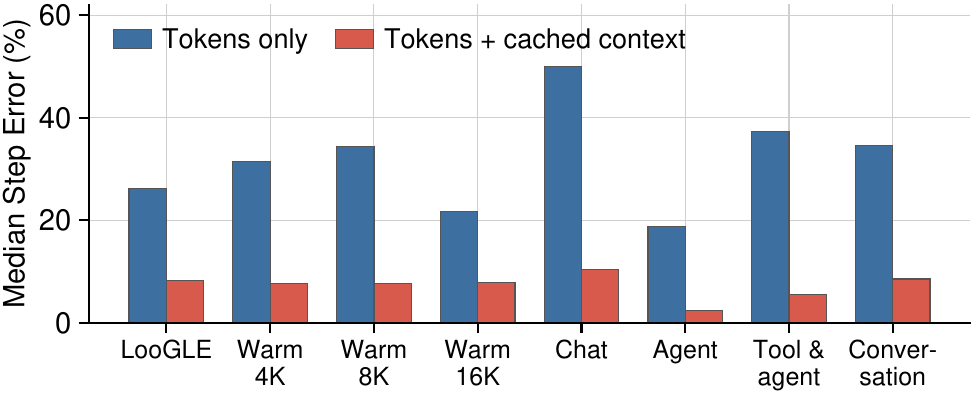}
\caption{Accuracy of the cost model. Counting cached context cuts the typical error from up to 50\% to at most 10\%.}
\label{fig:eval-costfit}
\vspace{-3mm}
\end{figure}

\noindent\textbf{Accuracy of the cost model.}
A scheduler handles hit requests only as well as its cost model predicts the time of a step.
In this experiment, we compare a token-only model, as a token-budget scheduler~\cite{slosserve} uses, with a model that adds the two context terms of \sys. We fit both models to \vllm steps of the other workloads and apply them to each workload.
Figure~\ref{fig:eval-costfit} shows that the token-only model errs by 19\% to 50\% on a typical step, while the context terms cut this error to 2\% to 10\% on every workload.
The token-only model predicts only 37\% to 50\% of the time of steps with hit requests on the warm 8K, warm 16K, and agent workloads. This is because the model does not count the cached KV that those steps read.
For steps with at most one prompt in the runs of \sys, its cost model stays accurate, with a median error of 2.8\% and a P90 error of 8.4\%, and only 3.1\% of these steps overrun by more than 20\%.

\begin{figure}[t]
\centering
\subfloat[Cached tokens]{\includegraphics[width=0.48\linewidth]{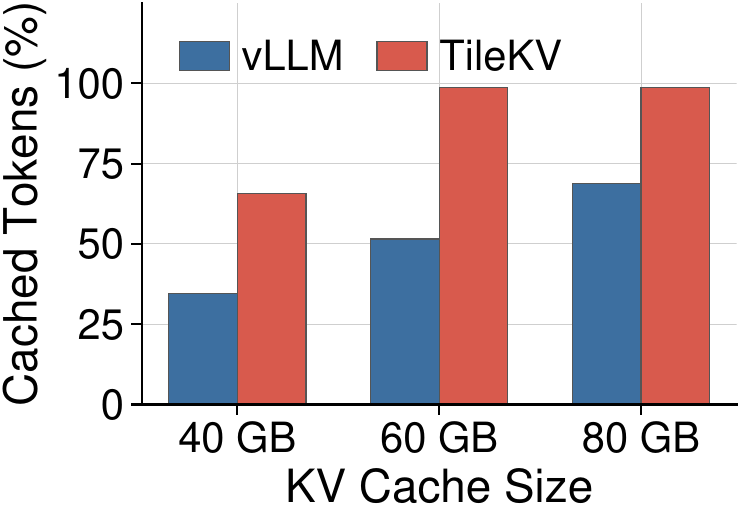}\label{fig:eval-share}}\hfill
\subfloat[Attainment]{\includegraphics[width=0.48\linewidth]{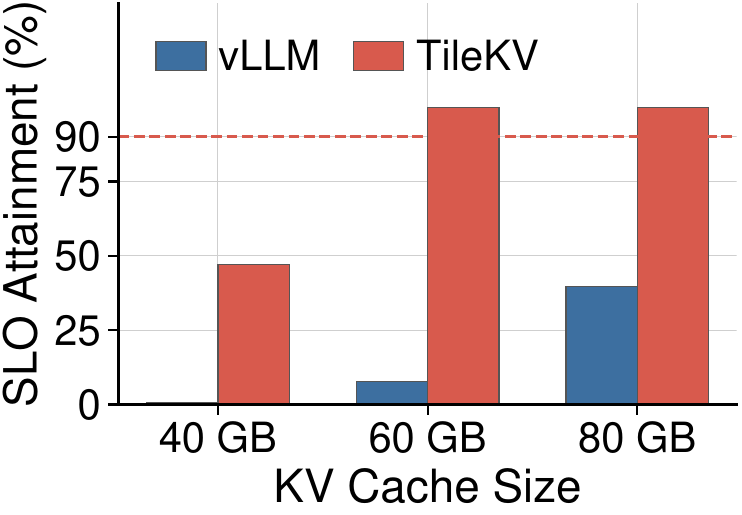}\label{fig:eval-pool}}
\caption{Impact of KV cache size on LooGLE. \sys keeps most prompt tokens cached with half of the cache.}
\label{fig:eval-size}
\end{figure}

\begin{figure}[t]
\centering
\subfloat[Warm 16K]{\includegraphics[width=0.48\linewidth]{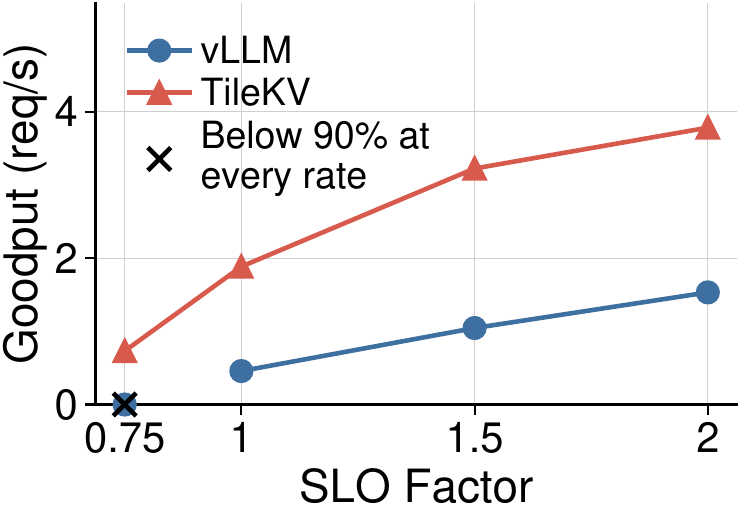}\label{fig:eval-slo16}}\hfill
\subfloat[Chat]{\includegraphics[width=0.48\linewidth]{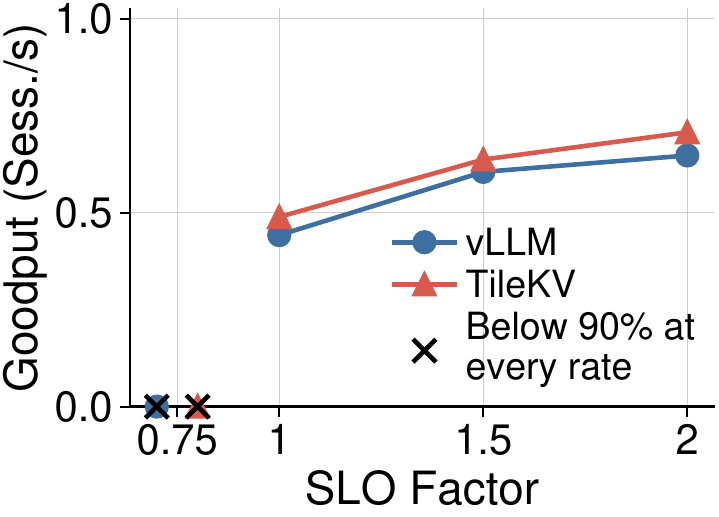}\label{fig:eval-slochat}}
\caption{Impact of SLOs. \sys keeps its advantage when the SLOs become looser.}
\label{fig:eval-slo}
\end{figure}

\noindent\textbf{Impact of KV cache size.}
The documents of LooGLE do not fit in the cache of \vllm. To see how much memory each system needs, we run LooGLE at 0.37 req/s with caches of 40, 60, and 80\,GB.
Figure~\ref{fig:eval-size}~(a) shows that \sys serves 66\% of prompt tokens from a 40\,GB cache and 99\% from 60\,GB, while \vllm serves 69\% even with 80\,GB. This is because each cached token of \sys takes about half the bytes.
As a result, in Figure~\ref{fig:eval-size}~(b), \sys meets the SLO for 47.0\% of requests with half of the cache, more than the 39.6\% for \vllm with all of it, and for 100\% with 60\,GB.

\noindent\textbf{Impact of SLOs.}
We now inspect whether the gain depends on how strict the SLOs are. We rescore every run with both SLOs multiplied by a common factor, while \sys still plans for the default SLOs.
Figure~\ref{fig:eval-slo} shows that \sys keeps its advantage when the SLOs become looser.
On the warm 16K workload, \sys outperforms \vllm by 4.12$\times$ at the default SLOs and by 2.47$\times$ at a factor of 2. The ratio shrinks because looser SLOs raise the goodput of both systems, but the lead of \sys grows from 1.43 to 2.25\,req/s.
On chat, decoding bounds both systems. \sys stays ahead by 1.05$\times$ to 1.11$\times$ at factors of 1 to 2, and neither system reaches 90\% at its lowest load at a factor of 0.75.
At that factor, \sys still sustains 0.73\,req/s on the warm 16K workload, where \vllm does not reach 90\% at its lowest load.

%% file: sections/relatedwork.tex
\section{Related Work \label{relatedwork}}

\noindent\textbf{KV cache management and scheduling.}
GPU serving systems share or index cached blocks~\cite{vllm,sglang}, route requests by prefix and load~\cite{preble,lmetric}, keep prefixes in host memory and SSDs~\cite{cachedattention,pensieve,mooncake,strata}, and compress~\cite{cachegen} or offload KV~\cite{echo,directkv}.
FastDecode and NEO run decode attention on CPUs, limited in each step by context length~\cite{fastdecode,neo}, but neither reuses prefixes.
Hybrids run layers and attention~\cite{amxllm,lia}, experts, or FFN neurons~\cite{ktransformers,localmoe,kairox} on CPUs, which is complementary.
Schedulers estimate step times from token counts~\cite{sarathi,slosserve}, and some also count cached context~\cite{mooncake,strata}.
\sys computes on the whole cache in host memory and forms steps by the time of using cached KV, not capacity alone.

\noindent\textbf{Attention kernels and KV formats.}
GPU kernels reuse each key block for many queries~\cite{flashattention,flashattention3}, fuse grouped query heads with query tokens in tiles~\cite{flashinfer}, batch queries that share a prefix~\cite{hydragen,chunkattention}, or split long contexts~\cite{flashdecoding}.
On CPUs, AMX kernels add sparsity~\cite{sparamx} or reuse KV in prefill~\cite{cacpu}, and \ovms keeps 8-bit KV~\cite{openvino-kvquant,openvino-pa}.
KV quantization converts values to 16 bits before arithmetic~\cite{kivi,kvquant,qserve}, and 8-bit attention kernels keep the value matrix in 16 bits~\cite{sageattention} or transpose it in the kernel~\cite{flashattention3}.
On GPUs, vLLM can store INT8 KV with one scale per token and head, but its kernel converts the integers to floating point before each product.
\sys shares each read among the new tokens and grouped query heads of one hit request and designs this sharing and its KV format for a CPU matrix engine.

%% file: sections/conclusion.tex
\section{Conclusion \label{conclusion}}

We presented \sys, a KV cache for LLM serving on CPUs with matrix engines.
This work shows that two premises behind GPU KV caches are not valid on CPUs, whose matrix engines read cached KV in many passes and cannot multiply quantized formats.
Based on this observation, \sys presented several mechanisms to make the KV cache efficient for CPU matrix engines.
We hope that this work encourages the community to revisit other serving techniques whose costs were set by GPU memory hierarchies, as their trade-offs may be fundamentally different in CPU-only serving.
\\
\textbf{Ethics:} This work raises no ethical issues.
\\
\textbf{AI usage disclosure:} Under the authors' supervision, we used AI tools to implement the system and proofread the paper. The authors validated all AI-generated outputs and take full responsibility for the paper.

%% file: sections/ack.tex
\section*{Acknowledgement}
This research was sponsored by the National Research Foundation of Korea (NRF) grants funded by the Ministry of Science and ICT (No. RS-2025-00522990). Gyuyeong Kim is the corresponding author.